\documentclass[pdflatex,sn-mathphys-num]{sn-jnl}% Math and Physical Sciences Numbered Reference Style
\usepackage{graphicx}%
\usepackage{multirow}%
\usepackage{amsmath,amssymb,amsfonts}%
\usepackage{amsthm}%
\usepackage{mathrsfs}%
\usepackage[title]{appendix}%
\usepackage{xcolor}%
\usepackage{textcomp}%
\usepackage{manyfoot}%
\usepackage{booktabs}%
\usepackage{algorithm}%
\usepackage{algorithmicx}%
\usepackage{algpseudocode}%
\usepackage{listings}%
\usepackage{rotating}%
\newcommand{\farcs}[2]{#1\overset{^{\prime\prime}}{.}#2}
\newcommand{\micron}{\mu\mathrm{m}}
\newcommand{\muasec}{\mu\mathrm{arcsec}}

\theoremstyle{thmstyleone}%
\theoremstyle{thmstyletwo}%

\theoremstyle{thmstylethree}%

\begin{document}

\title[Discovery of a compact 12,000 solar mass perturber in a quasar lens]{Discovery of a compact 12,000 solar mass perturber in a quasar lens}


\author[4]{\fnm{K.} \sur{Abd El Dayem}}
\author[9]{\fnm{R.} \sur{Abuter}}
\author[11,14]{\fnm{N.} \sur{Aimar}}
\author[9,4]{\fnm{A.} \sur{Berdeu}}
\author[6]{\fnm{J.-P.} \sur{Berger}}
\author[2]{\fnm{G.E.V.} \sur{Blomfield}}
\author[2]{\fnm{G.} \sur{Bourdarot}}
\author[7]{\fnm{W.} \sur{Brandner}}
\author[2]{\fnm{Y.} \sur{Cao}}
\author[11,14]{\fnm{C.} \sur{Correia}}

% ...
\affil[2]{\orgname{Max Planck Institute for Extraterrestrial Physics}, \orgaddress{\street{Giessenbachstra{\ss}e 1}, \city{Garching}, \postcode{85748}, \country{Germany}}}
% ...
\affil[4]{\orgname{LIRA, Observatoire de Paris, Universit{\'e} PSL, CNRS, Sorbonne Universit{\'e}, Universit{\'e} de Paris}, \orgaddress{\street{5 place Jules Janssen}, \city{Meudon}, \postcode{92195}, \country{France}}}
\affil[5]{\orgname{Universit{\'e} C{\^o}te d'Azur, Observatoire de la C{\^o}te d'Azur, CNRS, Laboratoire Lagrange}, \orgaddress{\city{Nice}, \country{France}}}
\affil[6]{\orgname{Univ. Grenoble Alpes, CNRS, IPAG}, \orgaddress{\city{Grenoble}, \postcode{38000}, \country{France}}}
\affil[7]{\orgname{Max Planck Institute for Astronomy}, \orgaddress{\street{K{\"o}nigstuhl 17}, \city{Heidelberg}, \postcode{69117}, \country{Germany}}}
% ...
\affil[9]{\orgname{European Southern Observatory}, \orgaddress{\street{Karl-Schwarzschild-Stra{\ss}e 2}, \city{Garching}, \postcode{85748}, \country{Germany}}}
% ...
\affil[11]{\orgdiv{Faculdade de Engenharia}, \orgname{Universidade do Porto}, \orgaddress{\street{Rua Dr. Roberto Frias}, \city{Porto}, \postcode{4200-465}, \country{Portugal}}}
% ...
\affil[14]{\orgdiv{CENTRA - Centro de Astrof{\'\i}sica e Gravita\c{c}{\~a}o, IST}, \orgname{Universidade de Lisboa}, \orgaddress{\city{Lisboa}, \postcode{1049-001}, \country{Portugal}}}
% ...


\abstract{
The universe is expected to be filled with dark objects that interact with their surroundings primarily through gravity\citep{1978MNRAS.183..341W}. This includes dark matter halos that host all massive galaxies in the universe\citep{Berlind_2002}, and free-floating intermediate mass black holes\citep{Greene_2020}. Observations of flux anomalies of gravitationally-lensed quasars hint towards a population of low-mass dark matter halos of order million solar masses, with characteristics that challenge the cold dark matter (CDM) paradigm of the standard model of cosmology\citep{2021MNRAS.507.1662M,2025ApJ...994..201L,2026PhRvL.136n1001Y,2026arXiv260935974G}. Here, we report the discovery of a perturber of $\sim$12,000 solar masses towards image A of the quasar lens PTJ1330-0905 via spatially-resolved interferometric observations with the GRAVITY+ instrument. Data modelling shows that the perturber splits image A of the quasar's broad line region into four subimages. The perturber is required to be compact and its mass distribution is consistent with a point mass or a truncated steep cusp. Based on abundances, a collapsed dark matter halo is favoured over an intermediate mass black hole as the origin of the perturber. Such low-mass compact halos are expected in models of self-interacting dark matter\citep{Spergel:1999mh}, where a velocity-dependent cross section leads to gravothermal collapse\citep{Balberg2002}. The observations are incompatible with halos formed of canonical CDM\citep{2026arXiv260935974G}. 
}

\keywords{gravitational lensing, infrared interferometry, quasars, dark matter, intermediate mass black holes}

\maketitle

\begin{figure}
    \centering
    \includegraphics[width=0.5\linewidth]{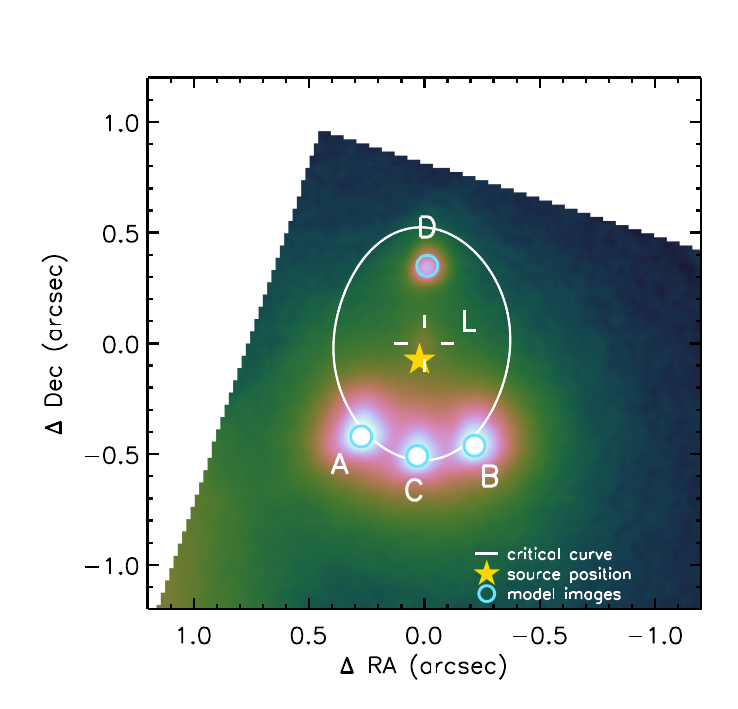}
    \caption{Near-infrared $K$-band image of PTJ1330 taken with the GRAVITY+ acquisition camera. The images ACBD and the lensing galaxy L are labelled. We also show the critical curve of the macrolens singular isothermal elliptical potential (solid line), the predicted image positions (blue circles) as well as the quasar position (yellow star).}
    \label{fig:acq_image}
\end{figure}

We observed the recently discovered, bright, quadruply-lensed $z=2.22$ QSO J1330--0905, dubbed ``Persephone's Torch'' (hereafter PTJ1330)\citep{davies26}. The four images are arranged in a simple ``circular kite'' configuration (see Fig.~\ref{fig:acq_image}). At the quasar's redshift, the broad H$\alpha$ line falls within the near-infrared $K$-band. Near-infrared magnitudes of the four images of $K(ABCD)=13.28/13.61/13.67/16.02$ and a nearby fringe-tracker source make it excellently suited for a first interferometric study of a lensed quasar with the GRAVITY+ instrument at the Very Large Telescope Interferometer (VLTI). 
%This extends existing studies of spatially-resolved kinematics of the broad-line region (BLR) of quasars to lensed sources where the BLR spatial resolution of the rotating gas is boosted along the stretch (tangential) direction of the lens mapping. 
The redshift of the lensing galaxy is not known, but the Einstein radius together with the velocity-dispersion function of elliptical galaxies and its brightness ($K\sim18.6\pm0.2$\,mag) constrain the redshift to $z_l\sim0.91^{+0.28}_{-0.27}$ (68\% confidence interval, see Methods section). For modelling, we choose a fiducial value of $z_l=0.9$ and quote redshift related uncertainties in the Methods. As noted in the discovery paper, the flux ratios of the four images of PTJ1330 are inconsistent with the expected magnification of the macrolens. This points towards additional microlensing in the system.

\begin{figure}
    \centering
    \includegraphics[width=1.0\linewidth]{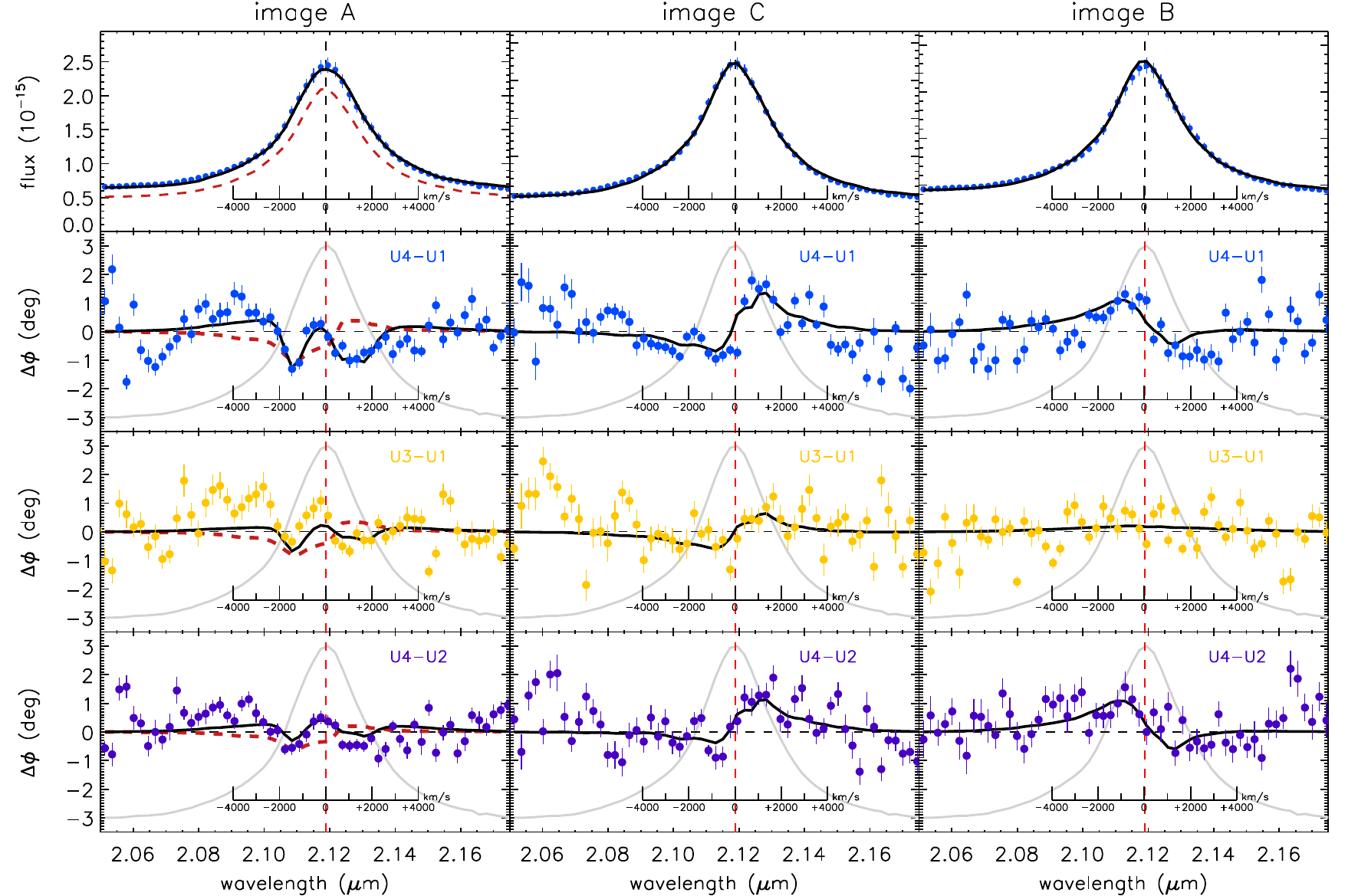}
    \vspace*{0.2cm}\\
    \hspace*{0.2cm}\includegraphics[width=0.97\linewidth]{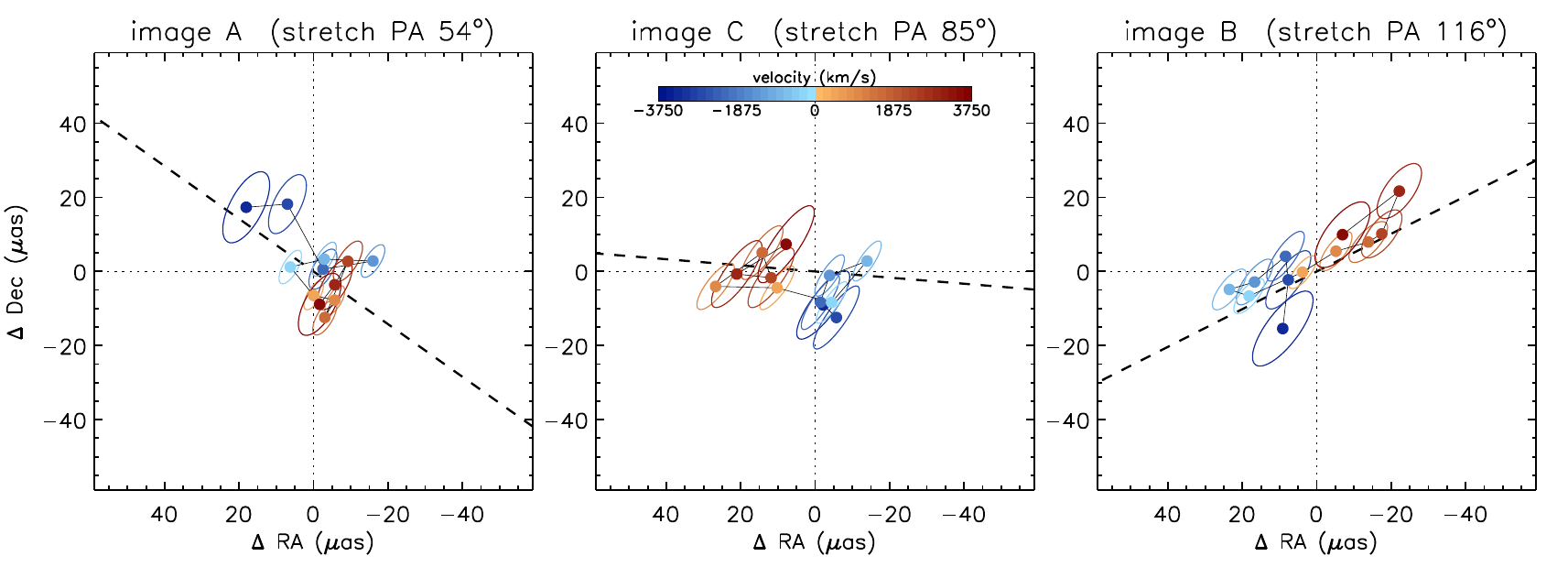}
    \caption{\textit{Top:} Fluxes and differential phases $\Delta\phi$ for images A (left), C (middle) and B (right) for the three longest baselines U4--U2, U4--U1, and U3--U1. The red-dashed lines highlight the best joint fit of the macrolens and BLR model to the astrometry of images A, B, C, and D from LBT imaging \citep{davies26}, fluxes, differential phases and differential visibilities of images B and C from GRAVITY+, with the closure phases taken as upper limits. For image A, the model represents the prediction for differential phases and the spectrum, illustrating its failure to reproduce the \textit{W}-feature. The black solid line includes an $11,500\,M_\odot$ point-mass perturber 0.52\,mas south-west of image A. This perturber reproduces the $\textit{W}$ feature. The bar at the bottom of each panel shows the velocity range used for model fitting.\newline \textit{Bottom:} Photocentre shifts with respect to the continuum of images A, C, and B. The dashed lines indicate the stretch direction of the macrolens model. Red and blue filled dots with error ellipses indicate the position of the photocentre for a given velocity bin. Approaching velocities are blue, receding velocities are red.}
    \label{fig:dphi_ave}
\end{figure}

Fig.~\ref{fig:dphi_ave} shows the differential phases and fluxes of the three brightest images A, C, and B averaged over three of the six baselines. They are arranged to match their on-sky positioning. Image D is faint and no conclusive phase signal could be extracted from the available data. In the small angle approximation, the differential phase signals are directly proportional to the offset of the photocentre. The photocentres are also shown in Fig.~\ref{fig:dphi_ave} (bottom row). Images B and C show clear \textit{S}-curves centred around the peak of the H$\alpha$ line. This is a clear sign of rotational motion of the gas in the broad-line region (BLR) around the central supermassive black hole (SMBH). The direction of the \textit{S} is flipped between images B and C as expected from the flip in parity of the magnification between those images. Image A does not show the expected \textit{S}-curve, but rather a \textit{W}-shape centred at the line peak. This indicates that the BLR in image A may be lensed differently than images B and C.

We perform joint modelling of the BLR dynamics and the macrolens. The model consists of an elliptical macrolens with external shear as well as a BLR consisting of an ensemble of clouds distributed in a thick disk around a central black hole according to a power law with positions and velocities drawn from inclined Keplerian orbits that preserve the power-law surface density distribution. As input to the model, we use the relative astrometry of the four images and the lensing galaxy as determined from the Large Binocular Telescope (LBT) image\citep{davies26} as well as the flux spectra, differential phases, and differential visibilities of images B and C from the GRAVITY+ interferometry. We also determine the closure phases of the baseline triangles, but due to the large uncertainties treat them as upper limits of any signal. The resulting fit of the differential phases is shown in Fig.~\ref{fig:dphi_ave} as a red-dashed line, including the predicted differential phase signal of image A. The best-fitting model includes a macrolens with Einstein radius $\theta_E=\farcs{0}{452} \pm \farcs{0}{005}$, a position angle of $PA_\mathrm{mac}=87^o\pm2^o$, an axis ratio of $q=0.62\pm0.06$ and external shear at the position of the system of $\gamma_\mathrm{shear}=0.066\pm0.02$ (see Fig.~\ref{fig:acq_image}). This is broadly consistent with the analysis of \citet{davies26}. The total magnification of the system is $\mu_\mathrm{tot}\sim51$. The BLR model implies a low-inclination system of $i=9^o\pm2^o$ with the major axis' receding side along $PA_\mathrm{BLR}=335^{+5}_{-9}\,^o$. The mean effective size of the BLR is inferred as $R_\mathrm{eff}=65^{+18}_{-13}\,\mathrm{ld}$ with a black hole mass of $\log M_\mathrm{BH} (\mathrm{M_\odot})=8.56^{+0.17}_{-0.16}$. Given the observed fluxes in each image and the magnification from the macrolens model, this implies a quasar that is accreting close to the Eddington limit. The size is smaller by about a factor of 2 than what would be expected from the local BLR size-luminosity relationship, but in line with other objects at cosmic noon and quasars accreting close to the Eddington limit\cite{GC24_RL}. The complete set of macrolens+BLR parameters is given in Extended Data Table~\ref{extdatatab:ptj1330_blrlens}.

As can be seen from Fig.~\ref{fig:dphi_ave}, the macrolens+BLR model does not reproduce the \textit{W}-signal in image A. The goodness-of-fit measures of the interferometric data for images B and C are $\chi^2_B=274$ and $\chi^2_C=241$, whereas image A has $\chi^2_A=594$. Since the stretch direction of the macrolens at image A is closely aligned with the minor axis of the BLR, we test whether this could cause the model for B and C to not reproduce image A by including image A in the fit. However, this causes the fit to significantly worsen for images B and C, without reproducing the $\textit{W}$ in A. We also test whether a one- or double-sided outflow could create the $\textit{W}$-shape. The presence of an extended outflow is suggested by an excess differential phase on the blue side for velocities $\lesssim-4,000\,$km/s. Outflows appear frequently in quasars on interferometric scales. They simultaneously create blue wings to the emission line, a one-sided, broad differential phase feature and may be detected in differential visibilities. In one high-$z$ case, the combination of a strong outflow and a weak BLR gave the appearance of a \textit{W}, centred on the red wing of the line \citep{GC26_z4}. In PTJ1330, the line shapes are very symmetrical without strong blue wings. In addition, images B and C show very clear \textit{S}-signals without a strong differential phase excess and the \textit{W} is centred at the peak of the line, not its red wing. Consequently, any outflow must be subdominant on the differential phases in the line centre. We briefly discuss results from adding an outflow to the BLR model in the Methods section and conclude that the presence of an outflow at $\lesssim-4,000\,$km/s does not materially affect the $\textit{W}$-feature within the $[-4,000,+4,000]$\,km/s velocity range. Therefore this range will be used for modelling.
.

Having excluded the BLR as the origin of the \textit{W}-feature, we consider additional micro-/millilensing affecting image A. For that, we add a perturber at the lens redshift in the vicinity of the light path of image A. We perform a broad scan of masses and arrangements. First, we test if individual stars in the lensing galaxy can cause the \textit{W}. We scan a radius of 1\,mas around image A with point masses in the range of $M_\mathrm{pert}=[0.13,400]\,M_\odot$. For the best models in this setup, stars at the lower mass end can cause distinct differential phase spikes/dips in very narrow wavelength ranges. However, they do not create a strong $\textit{W}$, yet produce a narrow amplification spike in the emission line, which is not seen in PTJ1330. At the higher mass end, the flux spike is dampened, but still present, and the \textit{W}-like feature is too shallow in amplitude compared to the observations. At the other end of the mass spectrum, we investigate if cold dark matter (CDM) subhalos can reproduce the observations. For that, we scan the mass range $M_\mathrm{pert}=[1.3\times10^5,1.3\times10^7]\,M_\odot$ with a Navarro-Frenk-White (NFW) profile \citep{1997ApJ...490..493N} and varying concentration. At the higher mass end, the best fitting models of such an extended distribution do not produce noticeable differential phase signals. Towards the lower mass end, such profiles create single-sided, broad dips, but no clear \textit{W}-feature. 

\begin{figure}
    \centering
    \includegraphics[width=0.97\linewidth]{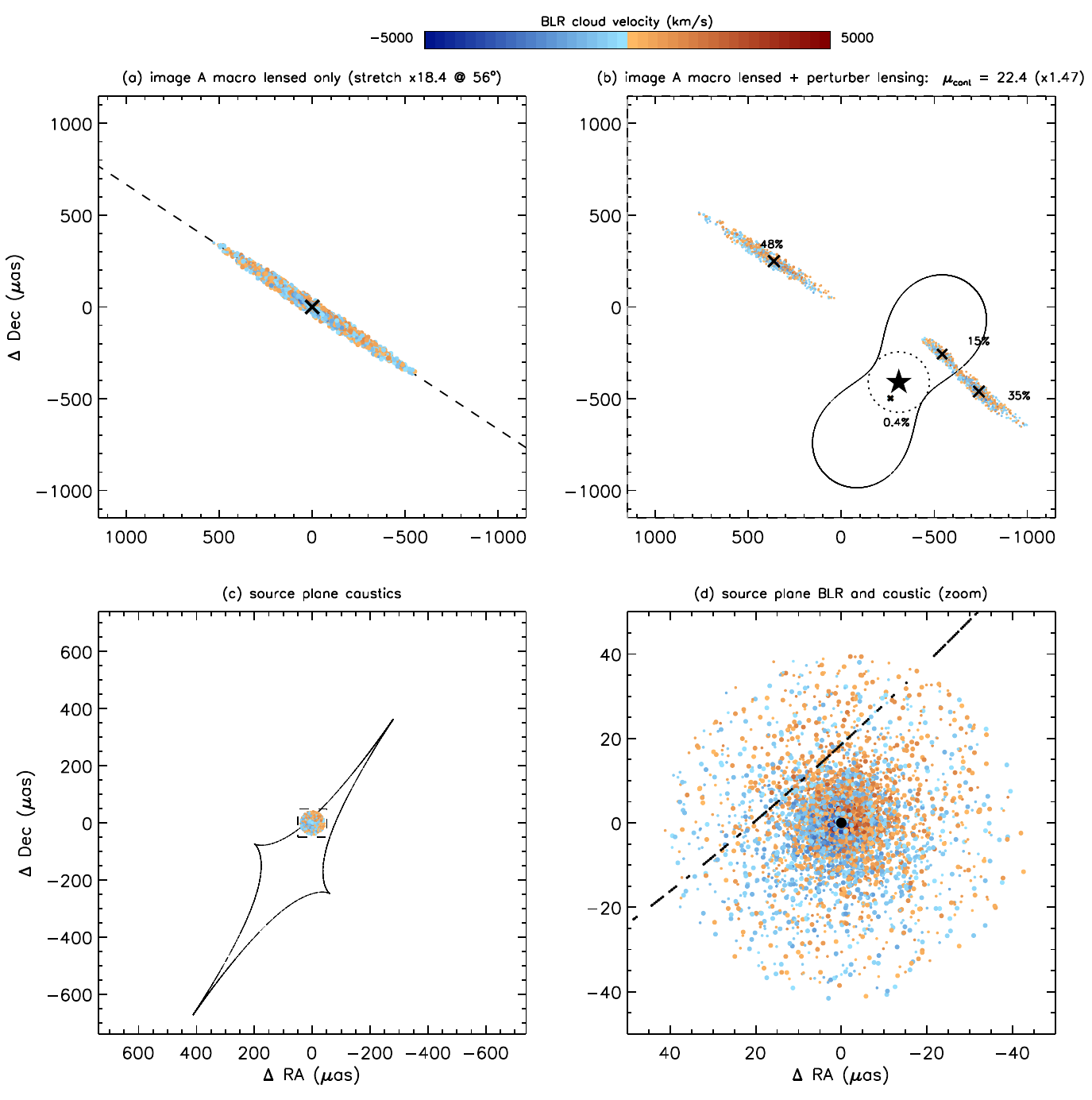}
    \caption{Perturbation of the BLR model of image A by the macrolens and the perturber. The coloured circles are sample BLR clouds ray-traced through the lensing configuration with the colour indicating their velocities. The black crosses indicate the continuum position. (a) The BLR model for image A lensed only by the macrolens. (b) Splitting of image A into four subimages when including the perturber lensing. The star symbol indicates the perturber position and the dotted line represents the Einstein radius of the perturber. The black line highlights the critical line of the perturber lens. (c) Source plane caustic lines with respect to the position of the BLR. (d) Zoomed-in source plane BLR model showing the cut of the caustic through the BLR.}
    \label{fig:full_perturber}
\end{figure}

These parameter scans narrow the mass and distance prior ranges for a full fit. Accordingly, we fit point and power-law mass distributions in the prior mass range $M_\mathrm{pert}=[1.3\times10^3,1.3\times10^5]\,M_\odot$ within $\pm1.2$\,mas of image A (see Table~\ref{tab:ptj1330_pars}). The power-law distribution is parameterised as a generalised halo density function of the form $\rho(r) = \rho_0\,[\,r^{-b}-(r^2+r_t^2)^{-b/2}\,]$, i.e. $\rho\propto r^{-b}$ inside $r_t$ and $\propto r^{-(b+2)}$ outside. This profile consists of a central cusp and steep outer decline and can be compared to predicted or inferred profiles of astronomical objects. The fitting result for the point mass is shown in Fig.~\ref{fig:dphi_ave} as a solid black line. Comparisons to all baselines for both models are shown in Extended Data Figs.~\ref{extdatafig:dphi_perturber} \& \ref{extdatafig:dphi_perturber_pl} and the corner plots for all model parameters can be found in Extended Data Figs.~\ref{extdatafig:corner_point} \& \ref{extdatafig:corner_powerlaw}. The perturber model parameters are listed in Table~\ref{tab:ptj1330_pars}. Based on the Bayesian log-evidence, both models reproduce the observations equally well and decisively better than no additional perturber. 
% TO BE ADDED: $\Delta\ln Z$ and $\Delta\chi^2$; no smooth macro-lens distortion of image A reproduces the \textit{W} as the best uniform local Jacobian leaves $\Delta\chi^2\approx100$ in the phases relative to the perturber]. 
For the fiducial lens redshift of $z_l=0.9$, the enclosed mass within the Einstein radius is $M_\bullet(<\theta_E)=11,490^{+1,100}_{-2,700}\,M_\odot$ for the point mass model and a total mass of $M_{pl}=12,190^{+1,080}_{-2,150}\,M_\odot$ for the power law. The perturber is located approximately $0.52\,$mas, or $4.1\,$pc in the lens plane, south-west of the image A position of the macrolens (see Fig.~\ref{fig:full_perturber}) and has an Einstein radius of $\theta_\mathrm{pert}\approx160\,\muasec$ ($R_E\approx1.2$\,pc) for the point mass and $\approx155\,\muasec$ ($R_E\approx1.2$\,pc) for the power law. This position is very close to the critical curve of the combined macrolens and perturber, which splits image A into 4 subimages. The observed photocentres represent the brightness-weighted average position in each wavelength. In this configuration, the total light of image A is boosted by $\sim45\%$ compared to the macrolens expectations, which explains most of its anomalous brightness.

\begin{figure}
    \centering
    \includegraphics[width=0.97\linewidth]{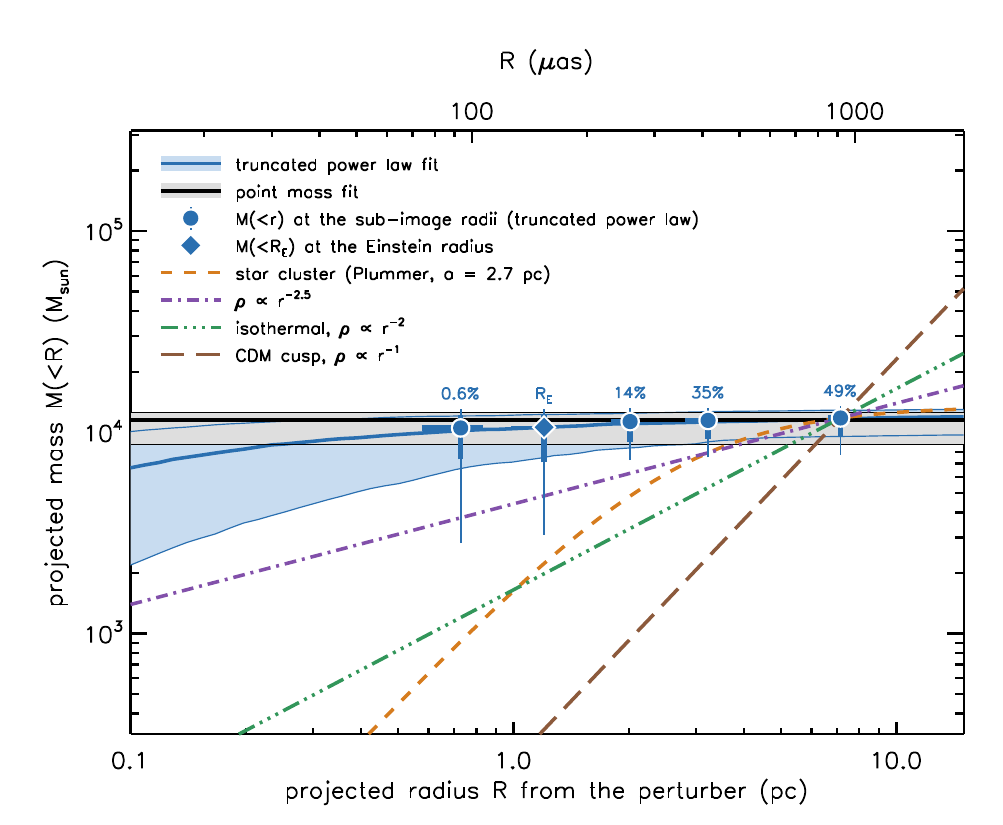}
    \caption{Constraints on the mass distribution of the perturber near image A. The blue data points with 68\% (thick bars) and 95\% (thin bars) confidence intervals show the enclosed mass $M(<r)$ within the Einstein radius $R_E$ and within the distances to the four subimages. The percentage values indicate their contributions to the flux of image A. We overplot several mass profiles: (1) a point mass (constant enclosed mass; grey shaded area), (2) the truncated power-law best fit model (blue-shaded area), (3) a Plummer profile representing a globular cluster with a core radius of $a=2.7\,\mathrm{pc}$, (4) a steep cusp $\rho \propto r^{-2.5}$, an isothermal mass density distribution $\rho \propto r^{-2}$, and a CDM cusp-like mass density distribution $\rho \propto r^{-1}$.}
    \label{fig:massprofile}
\end{figure}

The perturber modelling provides strong constraints on its structure. The differential phases are a measure of the positions and magnifications of the four subimages caused by the perturber. Since the lensing mean convergence at a projected distance $r$ from the perturber position, $\bar{\kappa}(r) = (M(<r)/M(<R_E)) \cdot (R_{\rm E}/r)^{2}$, is sensitive to the projected enclosed mass $M(<r)$, relative to the mass $M(<R_E)$ enclosed within the Einstein radius, adding mass outside of the Einstein radius will cause the subimage positions to shift further away from the perturber and increase the magnification. As such, the amplitude of the differential phases encodes information about how extended the mass profile of the perturber can be (see Extended Data Figure~\ref{extdatafig:A_profiles} for an illustration). In Fig.~\ref{fig:massprofile} we show the enclosed mass estimates within the Einstein radius as well as within the positions of the four subimages. The masses and confidence intervals have been calculated from the posterior samples of the truncated power-law fit. We compare those to the best-fit point mass and truncated power-law model as well as to several other profiles related to objects discussed in the following. The main conclusion from this analysis is that the mass density profile is consistent with a point mass, a power-law distribution with a truncation radius $r_t\lesssim R_E \sim 1.2\,\mathrm{pc}$, or a power-law density distribution steeper than $\rho \propto r^{-2.5}$ (with a more relaxed restriction on the truncation radius). 

\begin{table*}
  \centering
  \caption{Fitted parameters for the perturber near image A based on the point mass model and the power-law model. The masses refer to a fiducial lens redshift of $z_l=0.9$.}
  \label{tab:ptj1330_pars}
  \begin{tabular}{lccl}
    \hline
    Parameter & Value & Prior & Description \\
    \hline
    \multicolumn{4}{c}{\textit{\bf point mass}} \\ \hline
    $\Delta x_{\rm p}$ & $-307^{+26}_{-27}$ & $\mathcal{U}(-460, -160)$ & offset from image A, East ($\mu$as) \\
    $\Delta y_{\rm p}$ & $-421^{+34}_{-24}$ & $\mathcal{U}(-565, -265)$ & offset from image A, North ($\mu$as) \\
    $M_{\rm p}$ & $11,490^{+1,100}_{-2,700}$ & $\log\mathcal{U}(1\,340, 134\,000)$ & mass of the point lens ($M_\odot$) \\
    \hline
    \multicolumn{4}{c}{\textit{\bf Truncated power law}} \\ \hline
    $\Delta x_{\rm p}$ & $-309^{+33}_{-23}$ & $\mathcal{U}(-460, -160)$ & offset from image A, East ($\mu$as) \\
    $\Delta y_{\rm p}$ & $-394^{+39}_{-29}$ & $\mathcal{U}(-565, -265)$ & 
    offset from image A, North ($\mu$as) \\
    $M_{\rm p}$ & $12,190^{+1,080}_{-2,150}$ & $\log\mathcal{U}(1\,340, 134\,000)$ & total mass ($M_\odot$) \\
    $b$ & $2.03^{+0.44}_{-0.53}$ & $\mathcal{U}(1.5, 2.95)$ & density slope inside $r_{\rm t}$ \\
    $r_{\rm t}$ & $7.6^{+121.7}_{-2.6}$ & $\log\mathcal{U}(5, 1000)$ & truncation radius ($\mu$as) \\
    \hline
  \end{tabular}
\end{table*}

The mass of $(5-20)\times10^3\,M_\odot$ within the lens redshift uncertainty puts the perturber into a mass range that is sparsely populated by known objects. Candidates include intermediate mass black holes (IMBHs), low-mass globular clusters, or dark matter subhalos. A detailed quantitative discussion of population abundances of possible perturbers is presented in the Methods, and we summarise the key points in the following. Similarly to \citet{2026arXiv260935974G}, we find that globular clusters are relatively rare, in particular in this mass range. In addition, the compactness criterion requires a globular cluster to be core-collapsed and stripped of its envelope (see failure of the ``Plummer'' profile to reproduce the enclosed masses in Fig.~\ref{fig:massprofile}). With those constraints, we derive a number density within the light cone of image A of $\lesssim2\times10^{-3}\,\mathrm{kpc}^{-2}$ for a half-mass radius $<$1.1\,pc. IMBHs are consistent with the compactness of the enclosed mass and we investigate three channels: wandering relics from the cores of satellite galaxies, IMBHs in the centre of globular clusters, and primordial black holes. Relic black holes in the mass range in question are relatively rare with $\sim10^{-2}\,\mathrm{kpc}^{-2}$. IMBHs in globular clusters are inconsistent with the compactness criterion unless they have been completely stripped of their stellar cluster. In this case, their abundance is similar to that of globular clusters. The number density for primordial black holes has been estimated based on their formation scenario and link to dark matter. Using constraints from the cosmic microwave background \citep{2020PhRvR...2b3204S} provides an upper limit of $<3.3\times10^{-4}\,\mathrm{kpc}^{-2}$. Unlike IMBHs, dark matter halos are abundant in the universe. In dark matter models that either lack any non-gravitational interaction (e.g. the canonical cold dark matter) or where self-interaction is weak at high velocities, the halo mass function extends well below the perturber mass. However, we can exclude canonical cold dark matter halos as their NFW mass profile is too extended to be consistent with the perturber's compactness, even after accounting for tidal stripping of the envelope and high concentration. This is illustrated by the ``CDM cusp'' model in Fig.~\ref{fig:massprofile} that does not reproduce the observed mass distribution. On the other hand, self-interacting dark matter (SIDM) halos are predicted to undergo gravothermal collapse forming a steep cusp profile. Using dark matter subhalo abundance and evolution, we estimate the number density of collapsed SIDM halos within the light cone of image A as $\sim30\,\mathrm{kpc}^{-2}$. This makes SIDM halos more abundant by $\sim$3 orders of magnitude than the other candidates.

We can further probe consistency with a SIDM halo via the characteristics of the power law fit. The posterior of the power-law index, $b=2.03^{+0.44}_{-0.53}$ (Table~\ref{tab:ptj1330_pars}), is quite broad and the truncation radius lies within the Einstein radius ($r_t\lesssim1.0$\,pc). As such, while we do not directly probe the inner slope of the mass density distribution, the bound allows for steep inner cusp power-law indices of $>2.5$ (see Fig~\ref{fig:massprofile}), as predicted for collapsed SIDM halos by simulations and analytic models \citep{2021MNRAS.505.5327T,2025PhRvL.135v1001G,2026PhRvD.113f3024T}. It is worth noting, though, that most simulations do not cover masses as low as the perturber near image A. This is not a restriction of the SIDM model, nor does it imply a lower mass limit, but rather reflects the fact that lower masses have, until now, been considered inaccessible to observations. In this respect, SIDM halos have recently been invoked in interpreting the anomalous fluxes in some quasar lenses \citep{2021MNRAS.507.1662M,2025ApJ...994..201L,2026PhRvL.136n1001Y,2026arXiv260935974G} and a stellar stream \citep{2025ApJ...978L..23Z}. These studies constrain mass and sizes indirectly and are sensitive to perturbers with masses $\gtrsim10^6\,M_\odot$. The combination of mass and compactness of the perturber at image A will require a relatively high cross section of $\sigma/m\gtrsim250-300\,\mathrm{cm^2/g}$ at $\sim10\,\mathrm{km/s}$ reference velocity if tidal stripping accelerates collapse to within the available $\sim4-5$ Gyr. This is consistent with the estimates of \citet{2026arXiv260935974G}. It is worth noting that for short collapse time scales, SIDM halos may collapse into black holes, providing an IMBH formation channel that is directly linked to SIDM characteristics and halo abundance \citep{2023PhRvD.107h3010M}.

\section*{Methods}

\subsection*{Observations and Data Reduction}\label{sec:obsdr}

We observed PTJ1330 with the VLTI/GRAVITY instrument in the nights of 30 May, 31 May, 2 June and 30 June 2026\footnote{Observations taken as part of ESO programmes 117.29RJ and 117.2AT7.}. We used the GRAVITY-wide mode in medium resolution ($R\sim500$) with the Laser Guide Star facility. The star UCAC4 405-056926 ($K=11.3$\,mag, $9^{\prime\prime}$ from the science target) served as fringe tracker reference and was used for tip/tilt correction. The Observing Blocks (OBs) were set up to centre one of the quasar images (usually A) in the science fibre, take four observations, and then offset to another quasar image. Each observation was split into 4 subintegrations. In total, we took 16 observations of image A, 16 observations of image B, 15 observations of image C, and 26 observations of image D. Given that D is $\sim$2.5 mag fainter than the other images, the signal-to-noise ratio (SNR) is lower even with the increased number of observations.

The data were reduced with the publicly available GRAVITY Data Reduction software\footnote{\url{https://www.eso.org/sci/software/pipelines/}} and the GRAVITY \textit{python}\footnote{\url{https://gitlab.obspm.fr/gravity-devs/gravi\_tools}} tools provided by the instrument consortium similarly to other GRAVITY-wide quasar data \citep[][most notably setting the phase referencing to \textit{SELF\_REF}]{GC24_z2,GC26_z4}.

As we are interested in extracting potentially small features in phases and visibilities, we performed post-processing with two different strategies to help separate data reduction artefacts from real signal. Method 1 uses a two-step weighted-mean approach to first combine the data from the individual subintegrations to observations using the intermediate product \textit{astroreduced} files and then combine the observations across all nights to a final combined dataset. For that, the baseline-dependent SNR of the correlated fluxes $SNR_\mathrm{corr}$ and the SNR of the corresponding phase data $SNR_\mathrm{\phi}$ were calculated and weights of $w_\phi = (SNR_\mathrm{corr}\cdot SNR_\mathrm{\phi})^{2}$ and $w_V = (SNR_\mathrm{corr})^2$ were calculated for each subintegration. The subintegrations were combined using $w_\phi$ for phase data and $w_V$ for correlated flux and visibility data. The differential phase data of the individual observations were then corrected for the phase bias introduced by the air in the VLTI delay lines \citep[``PCA correction'';][PCA components calculated from 2025-2026 calibrator star data with the same GRAVITY setup]{GC20_IRAS09,GC26_z4}. In a second step, the SNR of each observation was calculated and all observations across different nights were combined with an $SNR^2$ weight. Method 2 uses the subintegration-combined data from the final \textit{dualscivis} files. Nightly data were combined and the per-night differential phase data were then PCA corrected. A final dataset was then produced by combining all nights. We checked the fully reduced data from both methods against each other and confirmed that the reported features do not depend on the data reduction strategy.

Total fluxes and correlated fluxes were calibrated for the first 3 of the 4 nights. In nights 1 and 3, we calculated transfer functions using the GRAVITY-wide binary reference star P0203-B (RA 155.8243, DEC $-$13.3777; FT star $K=5.4$, SC star $K\sim7.7$). In night 2, we used dual-field observations of the single star HD100689 ($K=8.8$).

\subsection*{Broad-line region and lens modelling}

We model the GRAVITY+ data in a multi-stage process. The main elements of the model are a kinematic model of the broad-line region (BLR) and a gravitational lensing model (``BLR+lens'' model). The BLR model is based on the \textit{CARAMEL} parametrisation \citep{Pancoast2014MNRAS} and has been applied to previous GRAVITY+ observations \citep{GC18_3C273,GC20_IRAS09,GC21_N3783,GC24_z2,GC26_z4}. We also use a second parametrisation of the mass distribution that follows the power-law approach of the \textit{CAT3D} model \citep{2010A&A...523A..27H}. We test all modelling results against both parametrisations and confirm that the results are consistent within the parameter uncertainty range. The lens modelling is based on the \textit{lenstronomy}\footnote{\url{https://github.com/lenstronomy/lenstronomy}} code \citep{Birrer2018PDU,Birrer2021JOSS}. We model the lens as a singular isothermal ellipsoid (SIE) with external shear. The SIE model fixes the density distribution to an $r^{-2}$ radial profile. This model removes one free parameter compared to a free elliptical power-law mass distribution and the choice is justified by the free ellipsoid modelling of \citet{davies26} that showed a power-law index close to $-2$. To explore the parameter space and find the highest likelihood set of parameters, we calculate nested sampling posteriors and evidences based on the \textit{dynesty}\footnote{\url{https://dynesty.readthedocs.io/en/latest/dynamic.html}} package \cite{Speagle2020MNRAS}. When combining the main elements of the BLR+lens model, some of the packages have been ported to other languages, modified, and/or integrated to achieve better performance. Where such modifications have been made, validation test cases have been run against the original versions of the codes.

The data used in our modelling consist of the astrometric data of \citet{davies26} including all four quasar images and the lensing galaxy, our GRAVITY+ $K$-band spectra of the four images, as well as differential phases, visibilities, and closure phases of images A, B, and C. While we detect a systematic offset from 0 by up to $\sim2^o$ in the closure phases, we treat these as upper limits. A closure phase signal of similar magnitude can be seen in calibrator stars taken in the same night when the SNR is artificially reduced by averaging fewer frames. As such, we cannot exclude a small bias to the closure phases, justifying their treatment as limits. The differential phases provide the strongest information for the kinematic signal of the BLR. The characteristic \textit{S}-signal is detectable above the noise level within $\pm4,000\,\mathrm{km/s}$ around the line peak at $\sim2.118\,\micron$. We use the interferometric data within this range ($2.090-2.146\,\micron$) for the modelling.

Due to the complexity of the model with 23 parameters, the modelling was performed in a multi-stage process. First, we fit the macrolens model only to the astrometric LBT data. We then use the posterior distributions of the macrolens parameters as priors for the full 23-parameter BLR+lens modelling. 

In a first set of modelling, we ran the BLR+lens model on the data of images A, B, and C. The $\chi^2$ for image A turned out more than twice as high as those for images B and C. This is consistent with the visual impression that the photocentres of image A do not follow an orderly red-blue separation as expected in a disk. We then only used data of images B and C and the fit to images B and C improved markedly from $\chi^2_{BC}=571$ to 515. This strongly implies that the BLR+lens model is a good representation for images B and C, but not for image A. In Extended Data Table~\ref{extdatatab:ptj1330_blrlens} we present the medians of the marginalised posterior distribution for all parameters in the BLR+lens model fit to images B and C including their 68\% confidence intervals. The table also lists the priors for each parameter and a description of each parameter. The accompanying Extended Data Figure~\ref{extdatafig:corner_s2} shows the 1- and 2-dimensional posterior distributions and confidence intervals. All parameters are well constrained within the prior ranges. 

To model image A, we then add a perturber near the light path of image A. As described in the main text, we first undertake a broad scan of the parameter space in mass and position for point masses as well as extended NFW and Plummer profiles. We also tested stellar fields where a few hundred to a few thousand stars between $0.3-3\,M_\odot$ were placed around image A. This excluded a large range of models due to their high $\chi^2$ and low $\ln Z$ values when combining the inference for differential phases, closure phases and line fluxes and shapes. We then performed formal fitting of image A in the mass range of $M_\mathrm{pert}=[1.3\times10^3,1.3\times10^5]\,M_\odot$. We first explore perturber positions in the entire range of $\pm1.2\,\mathrm{mas}$ around the nominal RA and DEC position of image A as inferred from the BLR and macrolens fits with fewer live points. Once a solution has been established, we restrict the range of perturber positions in the production run fits to $\pm150\,\muasec$ around the best-fit location obtained from the coarser fit.

A nested sampling run for all free parameters is computationally very expensive. Instead, we fix the BLR+lens model to its maximum likelihood parameter set. This reduces the parameter space to be explored from 30 to 7 for the point model and 32 to 9 for the power-law model and reduces the computations to reasonable run times. We then treat the BLR+lens parameters as hyperparameters and fold their posterior distributions into the perturber parameter posterior that includes the BLR+lens parameters. For that, we use the sampling-importance reweighting method \citep{rubin1987comment,Rubin1988,Smith1992Bayesian}, which we lay out below.

The resulting derived parameters are listed in Table~\ref{tab:ptj1330_pars} and the corner plot is shown in Extended Data Figures~\ref{extdatafig:corner_point} and \ref{extdatafig:corner_powerlaw} for the point mass and power-law fits, respectively. The comparison to the data of image A is shown in Extended Data Figs.~\ref{extdatafig:dphi_perturber} and \ref{extdatafig:dphi_perturber_pl} for the point mass and power-law models, respectively. 
As noted in the main text, differential phases at velocities $\lesssim-4,000\,\mathrm{km/s}$ show a systematic offset in the longest baselines, in particular for image A. This is in line with a small drop in the differential visibility and can be attributed to a larger scale outflow (several mas) that contributes a few percent to the total flux. To quantify the effect of this outflow, we examined the blue-wing residuals separately over $2.05$--$2.19\,\micron$, using a two-component H$\alpha$ model that includes an outflow in addition to the BLR. In the model, the outflow occupies a hollow bicone aligned with the BLR axis. The clouds have a radial speed that decreases with radius, a rotational component, and an isotropic velocity dispersion. Both emission components were then lensed including the macrolens and the perturber, and we computed differential phases and visibilities. The additional outflow contributes about $11\%$ of the intrinsic H$\alpha$ line flux and accounts for part of the blue-wing phase excess and visibility dip. However, it does not significantly affect the region in the line core that shows the $\textit{W}$. A detailed modelling of the BLR and outflow is beyond the scope of this paper and will be the subject of a future detailed analysis.
In addition, we highlight a narrow differential phase feature of $\sim0.5^o$ amplitude above/below the predicted BLR phase and $\pm0.005\,\micron$ width at about $2.16\,\micron$ on the longest baselines of image C. We attribute this to a stellar-mass microlensing event. Such a signal can be caused by a solar-mass star near the BLR ($r_*\sim20\,\muasec$) or a heavier object at a greater distance. Future modelling and monitoring of PTJ1330 will put tight constraints on the mass and position.
Finally, we note that as is typical of gravitational lensing observations, the inferred masses are subject to the mass-sheet degeneracy. Recent results of a population study of lensed quasars imply a mass-sheet parameter $\lambda\sim1.12^{+0.05}_{-0.06}$ \citep{2026PhRvD.114f3509S}. The resulting uncertainty on the mass of order $\sim$12\% is much smaller than the uncertainty of the lens redshift and marginalised uncertainty of the full BLR, macrolens, and perturber model. Furthermore, the perturber model requires precise locations of subimages and mass concentrations. This constrains the local convergence at different deflection angles, which strongly restricts the mass-sheet parameter.

\paragraph{Sampling-importance reweighting and Laplace approximation}
Our target posterior density distribution $p(\theta_{\rm pert}, \theta_{\rm BLR+lens} | O_{\rm ABC})$ can be written as the joint density distribution 
\begin{equation}
    p(\theta_{\rm pert}, \theta_{\rm BLR+lens} | O_A, O_{BC}) = \frac{p(O_A, O_{BC} | \theta_{\rm pert}, \theta_{\rm BLR+lens})\;\pi(\theta_{\rm pert})\; \pi(\theta_{\rm BLR+lens})}{p(O_A, O_{BC})}. 
\end{equation}
After replacing $p(O_A, O_{BC} |\theta_{\rm pert}, \theta_{\rm BLR+lens}) = \mathcal{L}_A(\theta_{\rm pert}, \theta_{\rm BLR+lens}) \cdot p(O_{BC} | \theta_{\rm BLR+lens})$ and $p(O_{BC} | \theta_{\rm BLR+lens}) \cdot \pi(\theta_{\rm BLR+lens}) = p(\theta_{\rm BLR+lens} \mid O_{BC}) \cdot p(O_{BC})$, we obtain
\begin{equation}
p(\theta_{\rm pert}, \theta_{\rm BLR+lens} | O_{ABC}) = \frac{\mathcal{L}_A(\theta_{\rm pert}, \theta_{\rm BLR+lens})\;\pi(\theta_{\rm pert})\;p(\theta_{\rm BLR+lens} | O_{BC})}{Z_A}
\end{equation}
with $\mathcal{L}_A(\theta_{\rm pert}, \theta_{\rm BLR+lens})=\exp(-\chi_{\rm A}^2/2)$ the likelihood of the image A observations given a parameter set of the BLR+lens model and the perturber model, $\pi(\theta_{\rm pert})$ the priors on the perturber parameters, and $Z_A = p(O_A|O_{BC}) = \iint \mathcal{L}_A(\theta_{\rm pert}, \theta_{\rm BLR+lens})\,\pi(\theta_{\rm pert})\,p(\theta_{\rm BLR+lens} | O_{BC})\;d\theta_{\rm pert}\,d\theta_{\rm BLR+lens}$ the total evidence of image A observations. We can then calculate the posterior density $p(\theta_{\rm BLR+lens} | O_{ABC})$ of the BLR+lens fit given observations for images A, B and C by integrating over the perturber parameter space and obtain
\begin{equation}
    p(\theta_{\rm BLR+lens} | O_{ABC}) = \frac{p(\theta_{\rm BLR+lens} | O_{BC})\;E(\theta_{\rm BLR+lens})}{Z_A}.
\end{equation}
Here $E(\theta_{\rm BLR+lens}) = \int \mathcal{L}_A(\theta_{\rm pert}, \theta_{\rm BLR+lens})\,\pi(\theta_{\rm pert})\,d\theta_{\rm pert}$ is the conditional evidence of image A observations given a BLR+lens parameter set. This can be calculated for all the samples from our BLR+lens model. For any perturber model fitting run to the observations of image A with a fixed BLR+lens parameter set, we get a conditional posterior 
\begin{equation}
    p(\theta_{\rm pert} \mid O_A, \theta_{\rm BLR+lens}) = \frac{p(\theta_{\rm pert}, \theta_{\rm BLR+lens} \mid O_{ABC})}{p(\theta_{\rm BLR+lens} \mid O_{ABC})} = \frac{\mathcal{L}_A(\theta_{\rm pert}, \theta_{\rm BLR+lens})\,\pi(\theta_{\rm pert})}{E(\theta_{\rm BLR+lens})}.
\end{equation}
Putting the two equations together, we can rewrite the target posterior distribution as
\begin{equation}
    p(\theta_{\rm pert}, \theta_{\rm BLR+lens} | O_{ABC}) = p(\theta_{\rm BLR+lens} \mid O_{ABC})\;p(\theta_{\rm pert} \mid O_A, \theta_{\rm BLR+lens})
\end{equation}

From the BLR+lens fit to images B and C, we obtain $N$ equal-weight posterior samples $\theta_k$ of $p(\theta_{\rm BLR+lens} | O_{\rm BC})$. Employing sampling-importance reweighting, we can approximate the full posterior density $p(\theta_{\rm BLR+lens} | O_{\rm ABC})$ by reweighting each sample $\theta_k$ with the conditional evidence $p(O_A|\theta_k) = E(\theta_k)$ of the observations of image A given that BLR+lens parameter sample, normalised by the sum over all samples,
\begin{equation*}
p(\theta_{\rm BLR+lens} | O_{\rm ABC})\approx \sum_k w_k\,\delta(\theta_{\rm BLR+lens} - \theta_k) = \sum_k \frac{p(O_{\rm A} | \theta_k)}{\sum_j p(O_{\rm A} | \theta_j)}\cdot \delta(\theta_{\rm BLR+lens} - \theta_k).
\end{equation*}  
In principle, calculating the posterior and evidence would require a full conditional refit. Instead, we can use the Laplace approximation \citep{Kass1995Bayes}, so that
\begin{equation*}
\begin{split}
            &\ln p(O_{\rm A} | \theta_k)  \approx \ln\mathcal{L}_{A,\max}(\theta_k) + \ln\pi(\hat\theta_k) + \frac{d}{2}\ln 2\pi + \frac{1}{2}\ln|\Sigma_k|, \ \mathrm{and} \\
            &\ln Z_A/Z_0 = \ln \Big[\frac{1}{N}\sum_j p(O_{\rm A} | \theta_j)\Big] - \ln Z_0  \approx \ln\Big\langle \exp\big[\ln\mathcal{L}_{A,\max}(\theta_k) - \ln\mathcal{L}_{A,\max}(\theta_0)\big]\Big\rangle_k ,
    \end{split}
\end{equation*}
where the second line assumes the same posterior volume $|\Sigma_k|$ ($\Sigma_k$ is the inverse Hessian of $-\ln(\mathcal{L}_A\cdot\pi)$ at $\hat\theta_k$) and prior density $\pi(\hat\theta_k)$ for all samples.
Here $\hat\theta_k = \arg\max_{\theta_{\rm pert}}\ \mathcal{L}_A(\theta_{\rm pert}, \theta_k)$ refers to the best fit to image A's observations for the BLR+lens sample $\theta_k$ within the prior bounds, $d$ is the number of free parameters of the image-A fit, i.e. the perturber parameters plus image A flux factors and continuum offsets (7 for the point mass, 9 for the power-law model), $Z_0=E(\theta_0)$ the evidence of the conditional perturber fit at the maximum-likelihood solution $\theta_0$ of the BLR+lens fit to images B and C. With this, we can approximate the target density distribution $p(\theta_{\rm pert} | O_{ABC})$ as
\begin{equation}
    p(\theta_{\rm pert} | O_{ABC}) \approx \sum_k \; w_k \; p(\theta_{\rm pert} | O_A, \theta_k),
\end{equation}
which can be approximated without a full fit. Here, $p(\theta_{\rm pert}\,|\,O_A,\theta_k)$ is approximated by the conditional posterior at $\theta_0$, shifted to $\hat\theta_k$.

\subsection*{Lens redshift and uncertainty of inferred perturber properties}

\begin{figure}
    \centering
    \includegraphics[width=0.8\linewidth]{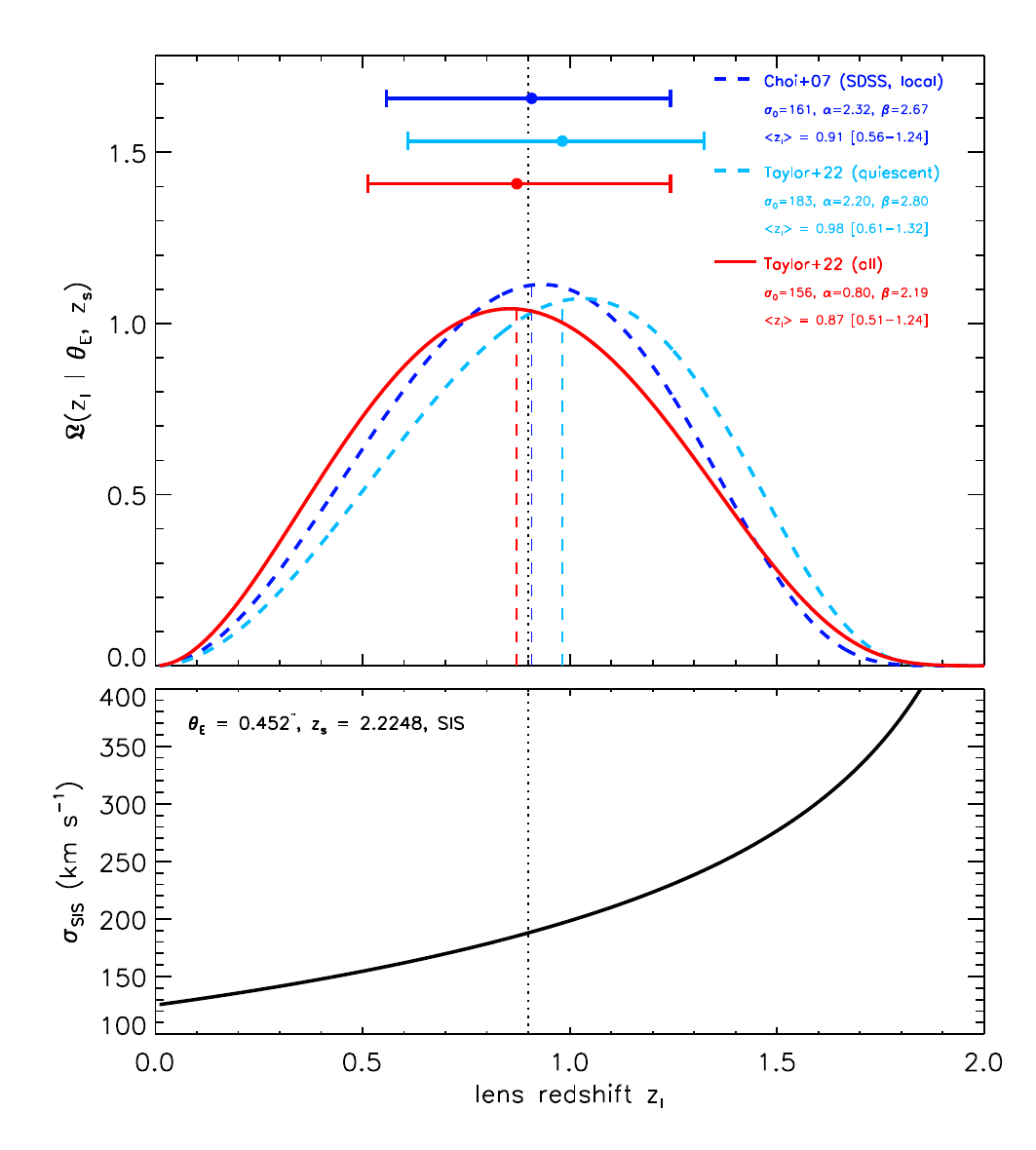}
    \caption{Redshift likelihood function for the lensing galaxy of PTJ1330 based on 3 different density distributions from \citet{2022ApJ...939...90T} and \citet{2007ApJ...658..884C}. In the lower panel, we also show the corresponding velocity dispersion based on a singular isothermal sphere (SIS) for an Einstein radius of $\theta=\farcs{0}{452}$. The dotted line highlights our fiducial lens redshift $z_l=0.9$.}
    \label{fig:z_likelihood}
\end{figure}

Based on near-infrared imaging data\cite{davies26}, the lens is assessed as an elliptical galaxy. With this information, it is possible to use elliptical galaxy velocity dispersion functions, the known source redshift of $z_s=2.22$, and the Einstein radius of the lensing configuration to constrain the likely range of lens redshifts $z_l$. For a singular isothermal sphere (SIS), the Einstein radius $\theta_E$ is
\begin{equation}
  \theta_E= 4\pi \left(\frac{\sigma_*}{c}\right)^2 \cdot \frac{D_{ls}}{D_s}
\end{equation}
where $\sigma_*$ is the stellar velocity dispersion of the galaxy, $D_{ls} = D_s - \frac{1+z_l}{1+z_s} D_l$, $D_s$ is the source distance, and $D_l$ is the lens distance. From these equations, $z_l$ can be inferred for given $\theta_E$ (here: $\farcs{0}{452}$), $\sigma_*$, and $z_s$ (here: 2.22). The likelihood distribution of $z_l$ then depends on the likelihood distribution of $\sigma_*(z)$. We adopt the form of the comoving number density of elliptical galaxies from \citet{2022ApJ...939...90T},
\begin{equation}
    \Phi \cdot d\sigma_* \propto \left(\frac{\sigma_*}{\sigma_0}\right)^{\alpha} \exp\left[-\left(\frac{\sigma_*}{\sigma_0}\right)^{\beta}\right] \frac{d\sigma_*}{\sigma_*}.
\end{equation}
From this, we can determine the $z$-dependent likelihood that an elliptical galaxy is projected within the area $\pi\theta_E^2$ against the background quasar,
\begin{equation}
    d\mathcal{L}^2 = \pi\theta_E^2 \cdot \Phi(\sigma_*(z_l,\theta_E)) \frac{\partial\sigma_*}{\partial\theta_E}d\theta_E \cdot \frac{(1+z_l)^2 D_l^2(z_l)}{E(z_l)} d z_l
\end{equation}
where $E(z)=H(z)/H_0$; $c\,(1+z_l)^2 D_l^2/H(z_l)$ is the comoving volume per unit redshift and solid angle. With $\theta_E \propto \sigma_*^2$, i.e. $\partial\sigma_*/\partial\theta_E = \sigma_*/(2\theta_E)$, we can compute the likelihood $\mathcal{L}(z_l | \theta_E, z_s)$ as
\begin{equation}
    \mathcal{L}(z_l | \theta_E, z_s) \propto \frac{(1+z_l)^2 D_l^2(z_l)}{E(z_l)}\left(\frac{\sigma_*}{\sigma_0}\right)^{\alpha} \exp\left[-\left(\frac{\sigma_*}{\sigma_0}\right)^{\beta}\right].
\end{equation}
Fig.~\ref{fig:z_likelihood} shows the likelihood curves based on a local sample of elliptical galaxies from SDSS \citep{2007ApJ...658..884C} as well as a $0.6 < z < 1$ sample \citep{2022ApJ...939...90T}. Adopting the distribution of \citet{2007ApJ...658..884C}, the 68\% confidence interval for the lens of PTJ1330 covers $z_l=[0.56-1.24]$ with a median of $\left<z_l\right>=0.91$. Alternatively, the distributions of \citet{2022ApJ...939...90T} give 0.87 [0.51--1.24] (all galaxies) and 0.98 [0.61--1.32] (quiescent). 

Additional constraints on the redshift come from the $K$-band brightness of the lensing galaxy. From the GRAVITY acquisition image, we measure $K=18.6\pm0.2 mag$. This implies a stellar mass of $\log(M_*/M_\odot) \approx 10.8$ at $z_l = 0.9$ for a passively evolving elliptical. Comparing the stellar velocity dispersion expected from the $M_*-\sigma$-relation \citep{2016ApJ...832..203Z} with the value implied by $\theta_E$ disfavours $z_l \lesssim 0.6$. Combined with the velocity dispersion function, the favoured redshift range is $z_l = 0.91^{+0.28}{-0.27}$. As such, we adopt a fiducial reference redshift of $z_l=0.9$ for our lens models.

The uncertainty of the redshift carries into some of the derived parameters. Dimensionless parameters of lensing (convergence $\kappa$ and shear $\gamma$), as well as $\theta_E$, are fixed by the data and do not depend on $z_l$. The critical surface mass density is $\Sigma_\mathrm{crit} = c^2/(4\pi G) \cdot D_s/(D_l D_{ls})$. This dependence is not restricted to $\Sigma_\mathrm{crit}$ but holds for surface density constraints at the position of an image. At the same time, lengths scale as $\ell = \theta D_l$ in the small angle approximation. So the physical Einstein radius in the lens plane scales as $R_E = \theta_E D_l$. For the mass within the Einstein radius $M(<\theta_E)$, we obtain $M(<\theta_E) = \pi R_E^2 \Sigma_\mathrm{crit} \propto D_l D_s / D_{ls}$. Similarly, any volume density $\rho$ transforms as $\rho \propto \Sigma/R \propto D_s/(D_l^2 D_{ls})$.

From these dependencies, we can calculate the uncertainty range of our derived parameters in comparison to the reference redshift of $z_l=0.9$. Table~\ref{tab:z_correct} lists the main derived physical properties of the reference model and the corresponding range in the $z_l=[0.56,1.25]$ interval. We also provide the correction factors calculated for the redshift range. This illustrates that our main conclusions do not critically depend on $z_l$ and are accurate to within a factor of $\sim$1.7. Importantly, the steepness of the surface density between perturber position and the positions of the subimages is not affected as it is a relative measure between distances that transform in the same way.

\begin{table}[]
    \caption{Variation of the derived properties of the perturber of image A over the redshift uncertainty range.}\label{tab:z_correct}
    \centering
    \begin{tabular}{l|c c c}
    \hline 
        Image A perturber characteristics &  reference & uncertainty range & correction \\
        &  $z_l=0.9$ & $z_l=[0.56-1.25]$ &  factors\\ \hline
        Einstein radius $R_E$ of perturber (pc) & 1.2 & [1.0--1.3] & [0.83--1.07] \\
        Mass $M(<\theta_E)$ ($M_\odot$, point mass) & 11,490 & [6,821--18,487] & [0.59--1.61] \\
        Total Mass $M_{\rm pl}(<\theta_E)$ ($M_\odot$, power-law) & 12,187 & [7,237--19,613] & [0.59--1.61] \\
        Critical surface density $\Sigma_\mathrm{crit}$ ($M_\odot/\mathrm{pc}^2$) & 2,330 & [2,007--3,272] & [0.86--1.41] \\
        Surface density $\Sigma(\mathrm{A})$ at image A ($M_\odot/\mathrm{pc}^2$) & $<$35 & [$<$30--$<$49] & [0.86--1.41] \\ \hline
    \end{tabular}
\end{table}

\subsection*{Abundance estimates for the origin of the perturber}

The perturber has a mass in the range of approximately $5\times10^{3}-2\times10^{4}\,M_\odot$ (including the uncertainty of the lensing galaxy redshift) and a surface density of $\gtrsim10^3\,M_\odot/\mathrm{pc}^2$, placing it in a region of parameter space sparsely populated by known astronomical objects. It falls within the range of elusive intermediate mass black holes (IMBHs) that require poorly constrained formation channels. Similarly, compact stellar clusters are usually more massive and, to be consistent with the constraints from modelling, require a combination of core collapse and stripping of the outer envelope. Finally, the mass, size, and surface density range is consistent with gravothermally collapsed dark matter halos in self-interacting dark matter (SIDM) models. 

In the following, we derive the number density of these objects within $0.5\,$mas of a quasar image in PTJ1330. For rare objects where the number of objects $N\ll1$, the surface number density can be derived as
\begin{equation}
n_\Sigma = \frac{N_{\rm lens} + N_{\rm los}}{\pi R_{\rm max}^2}
\end{equation}
% the prior likelihood $P$ for any object class is given by 
%\begin{equation}
%    P = n_\Sigma \pi R^2_\mathrm{max}
%\end{equation}
%with the projected radius $R_\mathrm{max}=0.52\,$mas and 
with $n_\Sigma=n_\Sigma^{(\mathrm{los})}+n_\Sigma^{(\mathrm{lens})}$ the combined number density along the line-of-sight and within the lensing galaxy, $N_{\rm lens}$ the number of objects associated with the lensing galaxy, and $N_{\rm los}$ the number of field objects along the line-of-sight interfering with the lensing cone. In the lens plane, the area $\pi R_\mathrm{max}^2 = 5.2 \times 10^{-5}\,\mathrm{kpc}^2$.

Both IMBHs and SIDM halos are dependent on the dark matter distribution due to their formation and seeding scenarios. The term $n_\Sigma^{(\mathrm{lens})}$ can be determined from the lens model and projected dark matter fraction at the Einstein radius. From the macrolensing model, we obtain a convergence at image A of $\kappa(A)=0.455$ and a critical surface density $\Sigma_\mathrm{cr}=2,330\,M_\odot/\mathrm{pc}^2$. Based on the stellar mass of the lensing galaxy (see previous section) and abundance matching \citep{2013MNRAS.428.3121M}, we can estimate a host halo mass of $M_\mathrm{lens}=2.8\times10^{12}\,M_\odot$ and a local dark matter fraction at image A of $f_{\rm DM}(A) \approx 0.65-0.80$ (Salpeter to Chabrier Initial Mass Function). We can then calculate the dark matter surface density at image A as
\begin{equation}
    \Sigma_\mathrm{DM}(A)=f_\mathrm{DM} \kappa_A \Sigma_\mathrm{cr} = (6.9-8.5)\times10^8\,M_\odot\,\mathrm{kpc}^{-2}
\end{equation}
The lens term of the surface number density is then $n_\Sigma^{(\mathrm{lens})} = N_\mathrm{lens} \Sigma_\mathrm{DM}(A)/M_\mathrm{lens}$ and the factor $\Sigma_\mathrm{DM}(A)/M_\mathrm{lens}=(2.5-3.1)\times10^{-4}\,\mathrm{kpc}^{-2}$ denotes the fraction of the lens galaxy's dark matter per unit area at image A.

Objects unrelated to the lensing galaxy can lie inside the $0.52\,$mas cone radius in front of or behind the lens. We determine their abundance from cosmic mean densities. Behind the lens, the rays that form image A converge, narrowing the effective cone in the stretch direction at a redshift $z>z_l$ by a factor $a(z)=|1-D_{lz}D_s/(D_z D_{ls})\cdot(1-\lambda_t)|$ with $\lambda_t=0.056$ the tangential eigenvalue of image A's lens mapping, $D_z$ the angular-diameter distance to redshift $z$ and $D_{lz}$ the distance between lens and redshift $z$. For $z<z_l$, there is no beam narrowing and $a(z<z_l)=1$. 

Now we consider the deflection by a point mass perturber $M_\mathrm{pert}$ close to the light path of image A. According to the lens equation, a perturber at redshift $0 < z < z_s$ moves a ray at angle $\theta$ in the image plane by $(D_{zs}/D_s)\cdot 4GM_\mathrm{pert}/(c^2 D_z \theta)$ in the source plane. For a fixed image plane angle $\theta$, we can then calculate a mass $M_\mathrm{eq}(z)$ that causes the same deflection as a mass $M_l$ in the lens plane as $M_\mathrm{eq}(z) = M_\mathrm{pert}(z_l) \cdot (D_{ls}/D_l)/(D_{zs}/D_z)$ and we have to account for the number density of objects with mass $M_\mathrm{eq}(z)$ along the light path. Here, we neglect the mixing terms between the macrolens and the perturber lensing effect. We can then calculate the number density of objects close to the light path by integrating their comoving number density $n(z,M_\mathrm{eq})$ as
\begin{equation}\label{eq:n_los}
    n_\Sigma^{(\mathrm{los})} = \int_0^{z_s} \frac{c\,(1+z)^2 D_z^2}{H(z)} a(z) n(z,M_\mathrm{eq}) dz
\end{equation}
with $D_z$ the angular-diameter distance to redshift $z$ and $H(z)$ the Hubble factor for our chosen cosmology.

For perturber populations that trace dark matter halos, $n(z,M_\mathrm{eq})$ can be inferred from the mean comoving dark matter density with $\bar\rho_\mathrm{DM,0}\approx3.33\times10^{10}\,M_\odot/\mathrm{Mpc}^3$ \citep{2020A&A...641A...6P}. The total dark matter mass in the cone with volume $V_\mathrm{max} = \pi \theta_\mathrm{max}^2 \int_0^{z_s} c\,(1+z)^2 D_z^2/H(z)\, dz$ is then
\begin{equation*}
    M_{\rm DM,cone} = \bar\rho_{\rm DM,0}\,\pi\theta_{\max}^2\left[\frac{(1+z_l)^3 D_l^3}{3} + \int_{z_l}^{z_s}a(z)\,\frac{c\,(1+z)^2 D_z^2}{H(z)}\,dz\right]
\end{equation*}
corresponding to the cone weighted by the beam narrowing $a(z)$. Evaluating this integral provides a total dark matter mass of $M_{\rm DM,cone}=1.7\times 10^4\,M_\odot$. From this estimate, we can calculate the number of dark matter field halos within the mass range of the observed perturber based on the cosmological halo density distribution. For that we follow the strategy of \citep{2026PhRvD.114d3044G} and \citep{2026arXiv260935974G}. The comoving number density of dark matter halos with mass $M_h$ is 
\begin{equation}\label{eq:st}
    \frac{dn}{d\ln M_h} = \frac{\bar\rho_{m,0}}{M_h}\,f(\nu)\,\left|\frac{d\ln\sigma(M_h,z)}{d\ln M_h}\right|
\end{equation}
based on the formulation of \citep{1999MNRAS.308..119S}. $f(\nu)$ is the multiplicity function, i.e. the fraction of all mass in halos per logarithmic interval of the peak height $\nu$ \citep{2001MNRAS.323....1S}. $\sigma(M_h,z)$ denotes the rms linear density fluctuations in spheres containing mass $M_h$, normalised to $\sigma_8$ inferred from the Planck data. We can then calculate $ n_\Sigma^{(\mathrm{los})} $ in eq.~\ref{eq:n_los} as
\begin{equation}
     n_\Sigma^{(\mathrm{los})}  = \int_0^{z_s}dz\,\frac{c\,(1+z)^2 D_z^2}{H(z)}\,a(z)\int_{\ln M_\mathrm{eq,1}}^{\ln M_\mathrm{eq,2}}\frac{dn(M_h,z)}{d\ln M_h(z)}\,d\ln M_h
\end{equation}
with $M_\mathrm{eq,1}$ and $M_\mathrm{eq,2}$ being the mass constraints for the perturber from the modelling. We numerically integrate this equation and find that the halo mass corresponding to the perturber mass at $z_l$ grows from $\sim2\times10^{4}\,M_\odot$ at low redshifts ($z=0.2$) to $\sim1.4\times10^5\,M_\odot$ at the lens redshift and about $2\times10^6\,M_\odot$ close to the source. The total number of field halos within the inferred mass range inside the cone is then $n_\Sigma^{(\mathrm{los})}=25\,\mathrm{kpc}^{-2}$. Note that this does not imply that all those halos are able to produce the lensing signal observed. The signal itself depends on the associated physical objects hosted by those halos (e.g. IMBH, collapsed SIDM halo) and will be constrained by the perturber modelling.

Finally, we can compare the field number density $n_\Sigma^{(\mathrm{los})}$ with the lensing galaxy's number density $n_\Sigma^{(\mathrm{lens})}$. As described in \citet{2026arXiv260935974G}, we can integrate the subhalo mass function within the halo (infall) mass range $[m_1,m_2]$ and within the area $A_\mathrm{max}=\pi R_\mathrm{max}^2$ from image A as
\begin{equation}\label{eq:n_sigma_lens}
    n_\Sigma^\mathrm{(lens)} = \int_{m_1}^{m_2}\frac{d^2N}{dm\,dA}\,dm = \Sigma_{\rm sub}\,F\,\frac{(m_1/m_0)^{1-\alpha}-(m_2/m_0)^{1-\alpha}}{\alpha-1}
\end{equation}
with $\Sigma_\mathrm{sub}=(0.10-0.15)\,\mathrm{kpc}^{-2}$ the subhalo number density near the Einstein radius per unit mass $m_0=10^8\,M_\odot$ (for a $10^{13}\,M_\odot$ total halo and $\alpha=1.9$, as inferred from N-body simulations/Galacticus). $F(M_{\rm host}, z_l) = \left(\frac{m_{\rm host}}{10^{13}\,M_\odot}\right)^{0.55}(z_l+0.5)^{0.37}$ is a rescaling factor to convert the published mass and density values to our $M_\mathrm{lens}$ and $z_l$ values. For the fiducial redshift of $z_l=0.9$, we obtain $F=0.56$. When folding in the uncertainty in $z_l=[0.56,1.25]$ and its associated impact on the lens mass (mass range $[1.0,6.9]\times10^{12}\,M_\odot$), we find $F=[0.29,1.0]$. Finally, we determine $n_\Sigma^\mathrm{(lens)}\sim16-25\,\mathrm{kpc}^{-2}$ for $[m_1,m_2]=(0.9-2.0)\times10^5\,M_\odot$. This is about the same number density as field halos.

\paragraph{Intermediate Mass Black Holes (IMBHs).}

We consider three different types of IMBHs: Wandering relic IMBHs, IMBHs within globular clusters, and primordial black holes. 

For wandering relic IMBHs, we follow \citep{2014ApJ...780..187R}. They estimate the number of subhalos within certain mass ranges for a Milkyway-type galaxy following the merger history and subhalo evolution with redshift. They then seed black holes either as heavy Pop III stellar remnants or as directly collapsed seeds. Within the mass range constrained by our lensing observations of $M=[5,20]\times10^{3}\,M_\odot$, they estimate $N_\mathrm{MW}\sim12-22$ for a Milkyway-type halo. As IMBHs are associated with subhalos, the IMBH number density follows the subhalo density, with IMBHs closer to the galactic centres typically having lost their original host satellite galaxies. We can then scale the number of IMBHs to the lens galaxy as $N_\mathrm{rIMBH} = N_\mathrm{MW} \cdot (M_\mathrm{lens}/1.93\times10^{12}\,M_\odot) \approx 17-31$. We can then calculate the number density of relic IMBH associated with the lensing galaxy in the lensing cone of image A as
\begin{equation}
    n_\mathrm{\Sigma;rIMBH}^{\mathrm{(lens)}}=N_\mathrm{rIMBH} \frac{\Sigma_\mathrm{DM}(A)}{M_\mathrm{lens}} = (4.3-9.7)\times10^{-3}\,\mathrm{kpc}^{-2}.
\end{equation}
This is consistent within a factor of $\sim$3 of the number density estimate by \citet{paynter2021evidence}. Field IMBHs add about 30\% to $n_\mathrm{\Sigma;rIMBH}$ (see above). Further, the number density may be larger by a factor of 2 if we consider that stripped IMBHs are preferentially found closer to the centre. As such, we adopt a final estimate for $n_\mathrm{\Sigma;rIMBH} = (0.6-2.5)\times10^{-2}\,\mathrm{kpc}^{-2}$. 

Primordial black holes have been suggested as a constituent of dark matter. Let us assume that a fraction $f_\mathrm{pBH}$ of dark matter is in the form of primordial black holes within the perturber mass range. For simplicity of the argument, we assume a single mass $M_\mathrm{pert}\sim10,000\,M_\odot$. Then we can estimate the number density of primordial black holes that act like the perturber within $R_\mathrm{max}$ for both the lens and field. For the lensing galaxy, we obtain
\begin{equation}
    n_\mathrm{\Sigma;pBH}^\mathrm{(lens)} =  f_\mathrm{pBH} \, \frac{\Sigma_\mathrm{DM}(A)}{M_\mathrm{pert}} = (7.4-9.1)\times10^{4}\,f_\mathrm{pBH}\,\mathrm{kpc}^{-2}
\end{equation}
For the field term $n_\mathrm{\Sigma;pBH}^\mathrm{(los)}$, only redshifts contribute where the equivalent mass $M_\mathrm{eq}(z)$ falls within the mass interval of the perturber, which is $0.44 \lesssim z \lesssim1.15$. We can then calculate the number density of field primordial black holes from eq.~\ref{eq:n_los} by integrating over the redshift range and obtain $n_\mathrm{\Sigma;pBH}^\mathrm{(los)} = 1.8\times10^{4}\,\mathrm{kpc}^{-2} \cdot f_\mathrm{pBH}$. As with dark matter halos, the lensing galaxy is a factor of $4-5$ more likely to host the perturber if it is a primordial black hole. The total number density of primordial black holes in the cone then adds to $n_\mathrm{\Sigma;pBH}=(0.9-1.1)\times10^{5}\,\mathrm{kpc}^{-2} f_\mathrm{pBH}$. For $f_\mathrm{pBH}$, there exist several observational and theoretical constraints. \citet{2022MNRAS.517.1086Z} summarise these bounds. Their own bound from the cosmic X-ray background, $f_\mathrm{pBH}\le3\times10^{-4}(30\,M_\odot/M)$ for $1-1000\,M_\odot$, extrapolated to $10^4\,M_\odot$, implies $f_\mathrm{pBH}\lesssim10^{-6}$. The strongest bound, from the cosmic microwave background including dark matter halos accreted by the primordial black holes \citep{2020PhRvR...2b3204S}, is $f_\mathrm{pBH}<3\times10^{-9}$. Therefore, the number density of primordial black holes with the right mass in the cone around image A is $n_\mathrm{\Sigma;pBH}<3.3\times10^{-4}\,\mathrm{kpc}^{-2}$ for the CMB bound.

We further consider the possibility of an IMBH in the centre of a globular cluster. $\omega$\ Cen is an example of a cluster with a candidate IMBH at its centre. \citet{2024Natur.631..285H} claim the dynamical detection of an IMBH with a firm lower mass limit of $\approx8.2\times10^{3}\,M_\odot$. $\omega$\ Cen's stellar cluster has a half mass radius of $\sim6-7\,$pc with a flat core of $\sim4\,$pc radius. The enclosed mass within the core is $\sim10^6\,M_\odot$ with a mean surface density near the core radius of $\sim 2\times10^{4}\,M_\odot/\mathrm{pc}^2$. The scaling of IMBH mass and core radius matches well the lensing configuration of perturber mass and distance to image A. Our lensing model tightly constrains the surface density distribution at the position of image A to $<35\,M_\odot/\mathrm{pc}^2$ due to the maximum convergence of $\kappa_\mathrm{pert}\lesssim0.015$ the perturber can add to the convergence of the macrolens. In addition, we can exclude a total mass $\gtrsim1.4\times10^4\,M_\odot$ within a few pc due to the limits on the closure phase signal. These constraints are incompatible with the mass distribution in $\omega\,$Cen. The largest stellar cluster allowed around the central cluster IMBH would be $\lesssim3\times10^{3}\,M_\odot$ for a half-mass radius of 2.7\,pc. This is 2 orders of magnitude lower than typical globular clusters. As such, we rule out an IMBH at the centre of a globular cluster as the origin of the perturber.

In summary, we can estimate the number density of IMBH in the light cone of image A as
\begin{equation}
    n_\mathrm{\Sigma;IMBH} = n_\mathrm{\Sigma;rIMBH} + n_\mathrm{\Sigma;pBH} \lesssim 3 \times 10^{-2}\,\mathrm{kpc}^{-2}.
\end{equation}

\paragraph{Dark matter halos}

Addressing the viability of dark matter halos as the nature of the perturber requires estimating the abundance in the preferred mass range and consistency of the compactness and mass constraints from the perturber modelling.

For a classical CDM halo with an NFW profile, the enclosed mass within radius $r$ is $M(<r)\propto r^2$. As such, the ratio of masses within image A position and the Einstein radius is $M(<4.1\,\mathrm{pc})/M(<1.2\,\mathrm{pc})\sim 14$. The constraint from the lens modelling is $M(<4.1\,\mathrm{pc})/M(<1.2\,\mathrm{pc})\lesssim 1.2$. This excludes CDM halos of any mass whose scale radius exceeds a few pc, i.e. all halos above $\sim10^3\,M_\odot$ with CDM concentrations. Only NFW halo profiles with $r_s\lesssim5\times10^{-4}\,\mathrm{pc}$ could match the compactness. However, to achieve a total mass in the range of the perturber, the concentration for an untruncated NFW profile would need to be $c\sim7\times10^5$. Alternatively, if an NFW profile is tidally truncated with a truncation radius $<1\,\mathrm{pc}$, the concentration would have to be $c\sim2000-5000$. These concentrations are 2$-$3 orders of magnitude larger than CDM halo concentrations and the truncation radius is about a factor of 20 smaller than the tidal radius if the halo were associated with the lensing galaxy. In turn, if we assume a CDM concentration and want to match the compactness, then the enclosed mass within the Einstein radius would be $<1.3\times10^3\,M_\odot$, inconsistent with the perturber model. In summary, the perturber model excludes CDM halos, including truncated halos, as the perturber.

Compact low-mass halos are a natural consequence of self-interacting dark matter (SIDM) models where the self-interaction cross section is dependent on velocity. These halos are prone to gravothermal collapse without a lower mass scale for subhalos. Our perturber modelling shows that fits with such mass density profiles are able to reproduce the perturber characteristics. To refine the abundance estimate of SIDM subhalos, we have to infer their abundance from eq.~\ref{eq:n_sigma_lens}. Scan fits of our observations with the collapsed halo profile of \citet{2026arXiv260935974G} with a central cusp mass density of $\rho\propto r^{-2.9}$ show that stripped subhalos in the mass range of $\sim(4-13)\times 10^5\,M_\odot$ at infall and field halos in the $(0.9-2.0)\times10^5\,M_\odot$ are compact enough to reproduce the perturber signal and perturber mass within the Einstein radius. Putting these mass ranges into eq.~\ref{eq:n_sigma_lens} leads to $n_\Sigma^\mathrm{(lens)}=5-13\,\mathrm{kpc}^{-2}$ and $n_\Sigma^\mathrm{(los)}=25\,\mathrm{kpc}^{-2}$ or a combined value of
\begin{equation}
    n_{\Sigma;\mathrm{SIDM}}=29-37\,\mathrm{kpc}^{-2}
 \end{equation}   
This implies that collapsed SIDM halos are 3 orders of magnitude more abundant than IMBHs in the perturber cone. A caveat of this estimate is that $_\mathrm{SIDM}$ assumes all halos have undergone collapse in a Hubble time. The collapse time scale is linked to their velocity-dependent cross section. \citet{2026arXiv260935974G} prefer a collapse time scale of 10\,Gyr, which corresponds to $f_\mathrm{coll}\approx0.3-0.5$ (field halos and subhalos). Even this modification does not materially change the conclusion that SIDM halos are orders of magnitude more abundant than IMBHs. We also note that field halos are more likely a priori than those associated with the lensing galaxies. However, our constraints on compactness suggest a collapsed halo that has been stripped of its outer envelope. This is much more likely in a scenario where the original subhalo falls into a larger halo. %Accordingly, we would expect that if the perturber is a SIDM halo, it will be associated with the lensing galaxy.

\paragraph{Compact core-collapsed stellar clusters}

Globular clusters are common around galaxies, in particular around elliptical galaxies that are commonly associated with strong lenses. As already hinted above (IMBHs in globular clusters), the main issue is the combination of mass and compactness constraints from the perturber modelling that sets boundaries on the type of globular cluster that is a viable option for the perturber. \citet{2026arXiv260935974G} model the abundance of globular clusters around elliptical galaxies through a Sersic profile. Evaluating their profile at image A, 3.54\,kpc from the centre, and using our host mass, we can estimate $\Sigma_\mathrm{GC}\sim1.8\times10^{5}\,M_\odot\,\mathrm{kpc}^{-2}$ near the Einstein radius of image A. With a mean globular cluster mass of $\left<m_\mathrm{GC}\right>=5\times10^{5}\,M_\odot$, we can calculate $n_{\Sigma,\mathrm{GC}}\sim0.4\,\mathrm{kpc}^{-2}$. Taking the mass function $\Phi$ of \citet{2026arXiv260935974G}, we can determine the fraction of clusters falling within the mass window of the perturber as
\begin{equation}
    f_{[m_1,m_2]} = \Phi\left(\frac{\log(2.0\times10^4)-\log\mu}{\sigma_\mu}\right)-\Phi\left(\frac{\log(6.7\times10^3)-\log\mu}{\sigma_\mu}\right) = 0.041
\end{equation}
with $\mu=2\times10^5\,M_\odot$ the median mass of the distribution and $\sigma_\mu=0.6$ as the log-normal standard deviation. As such, we obtain $n_\Sigma = f_{[m_1,m_2]} n_\Sigma = 0.015\,\mathrm{kpc}^{-2}$. Note that this calculation only counts clusters associated with the lensing galaxy. Given that globular clusters are highly concentrated towards galaxies, the field abundance along the light path outside of the lensing galaxy is assumed negligible.

This number density is already more than 3 orders of magnitude below SIDM halos. However, the requirement of a compact structure to reproduce the observations adds further limits. To fulfil the criterion of $M(<4.1\,\mathrm{pc})/M(<1.1\,\mathrm{pc}) \lesssim 1.2$, the cluster needs to be extremely compact. Core-collapsed clusters are, therefore, the only viable option. However, while the collapse concentrates the inner core, the half-mass radius typically still extends to a few pc. Milky Way globular clusters have a median half-light radius of $\approx2.6-3$\,pc with a scatter of $\approx0.15-0.3$\,dex \citep{2010arXiv1012.3224H}. Only a fraction of $\lesssim0.1$ of all core-collapsed clusters have $<1.1$\,pc to satisfy the compactness criterion. Therefore, the number density of finding a sufficiently compact globular cluster near image A is
\begin{equation}
   n_\mathrm{\Sigma;cGC} \lesssim 2\times10^{-3}\,\mathrm{kpc}^{-2},
\end{equation}
or $\sim$4 orders of magnitude below $n_\mathrm{\Sigma;SIDM}$.

In summary, based on the expected abundances of objects that cover the mass range of the perturber model and lens redshift uncertainty, we conclude that the abundances favour SIDM halos as the origin of the perturber by $\sim$3 orders of magnitude.

\backmatter

\bmhead{Supplementary information}
We present additional data figures and tables in the Extended Data Section.

%If your article has accompanying supplementary file/s please state so here. 

%Authors reporting data from electrophoretic gels and blots should supply the full unprocessed scans for key as part of their Supplementary information. This may be requested by the editorial team/s if it is missing.

%Please refer to Journal-level guidance for any specific requirements.

\bmhead{Acknowledgements}
GRAVITY+ is developed in a collaboration by the Max Planck Institute for extraterrestrial Physics, the Institute National des Sciences de l’Univers du CNRS (INSU) with its institutes LIRA / Paris Observatory-PSL, IPAG / Grenoble Observatory, Lagrange / C{\^o}te d’Azur Observatory and CRAL / Lyon Observatory, the Max Planck Institute for Astronomy, the University of Cologne, the CENTRA - Centro de Astrofisica e Gravita\c{c}{\~a}o, the University of Southampton, the Katholieke Universiteit Leuven, University College Dublin, Universidad Nacional Aut{\'o}noma de M{\'e}xico and the European Southern Observatory. We are grateful to ESO and the Paranal staff, and to the many scientific and technical staff members in our institutions, who helped to make GRAVITY and GRAVITY+ a reality. SFH thanks Tom Collett for insightful discussions on the interpretation of the lensing data.

\section*{Declarations}

%Some journals require declarations to be submitted in a standardised format. Please check the Instructions for Authors of the journal to which you are submitting to see if you need to complete this section. If yes, your manuscript must contain the following sections under the heading `Declarations':

\bmhead{Funding}
SFH acknowledges support through UK Research and Innovation (UKRI) under the UK government’s Horizon Europe Funding Guarantee (EP/Z533920/1, selected in the 2023 ERC Advanced Grant round) and an STFC Small Award (ST/Y001656/1). JS was supported by the National Natural Science Foundation of China (NSFC; Grant No. 12573014) and Max Planck Partner Group established between the Max Planck Institute for Extraterrestrial Physics and the Kavli Institute for Astronomy and Astrophysics at Peking University. JS and LCH were supported by the China Manned Space Program (CMS-CSST-2025-A09). LCH was supported by the National Science Foundation of China (12233001) and the China Manned Space Program (CMS-CSST-2025-A09). J.S-B. acknowledges the support received by the UNAM DGAPA-PAPIIT project AG-101025 and to the SECIHTI Ciencia de Frontera project CBF-2025-I-3033. This work has been supported by the French Agence Nationale de la Recherche (ANR) through contracts AGN\_Melba ANR-21-CE31-001 and ExoVLTI ANR-21-CE31-0017. We also thank the Funda\c{c}{\~a}o para a Ci{\^e}ncia e Tecnologia (FCT), Portugal, for the financial support to the Center for Astrophysics and Gravitation (CENTRA/IST/ULisboa) through grant No. UID/PRR/00099/2025 (https://doi.org/10.54499/UID/PRR/00099/2025) and grant No. UID/00099/2025 (https://doi.org/10.54499/UID/00099/2025). POP acknowledges support from the National Programme ASTRO from the CNRS and the French space agency (CNES). JS-B acknowledges the support received by the UNAM DGAPA-PAPIIT project AG 101025 and from the SECIHTI Ciencia de Frontera project CBF-2025-I-3033.

\bmhead{Author contributions}
SFH, DL, JS, FE, ES, TS, and RD designed the study. SFH, SF, and JS reduced and calibrated the data. RL and SFH modelled the lensing and BLR data. The data, modelling, and interpretation were facilitated through regular discussions amongst SFH, JS, ES, TS, RD, SF, RL, CW, CR, KAL, RP, YC, MS, FM, JL, CS, BL, FD, and MJT. RA, AB, JPB, GB, WB, CC, DD, FE, MF, HF, RGL, SG, XH, MH, JKo, RL, SL, OL, JBLB, BL, FMi, MM, NM, HN, SO, TO, KP, GP, RP, POP, SR, SRD, NP, JSB, JSa, SS, JSc, TTS, CSt, MS, PT, JW, GZ contributed to the software and hardware of GRAVITY and GRAVITY+. LD, FE, SFH, PK, SL, JL, MN, JO, FS, JSt, CSy worked on the data reduction and the code for it. The project was managed by FE, LEO, PG, RG, SG, FG, JKa, LK, DL, AM, TO, TP, ES, JW, and FDS. All authors contributed to the development and construction of GRAVITY+, the interpretation of the data, and/or the preparation of the manuscript.

\bmhead{Competing interests}
The authors declare no competing financial interests. 

\bmhead{Materials \& Correspondence}
Correspondence and requests for materials should be  directed to S. F. Hoenig (\href{mailto:s.hoenig@soton.ac.uk}{s.hoenig@soton.ac.uk}).

%\item Ethics approval and consent to participate
%\item Consent for publication

\bmhead{Data availability} The GRAVITY+ data used in this study are publicly available on the ESO archive (\url{https://archive.eso.org/eso/eso\_archive\_main.html}) under Programme IDs 117.29RJ and 117.2AT7.


\bmhead{Code availability} The software to reduce the GRAVITY data is publicly available (\url{https://www.eso.org/sci/software/pipelines/gravity/}).

\bmhead{AI Use Declaration} Anthropic's Claude Opus 5.5 has been used to translate and synthesise modules of the BLR and lensing models, for performance optimisation, to translate mathematical equations into code for numerical integration, as well as to generate scripts for plotting the data and models. All code has been validated against test cases in the literature and/or the original open-source software package as applicable.

\bibliography{sn-bibliography}% common bib file

\clearpage

\begin{appendices}
\renewcommand{\figurename}{Extended Data Fig.}
\renewcommand{\tablename}{Extended Data Table}

\section*{Extended Data}

\begin{sidewaystable*}
  \centering
  \caption{Marginalised posterior values for the BLR+lens model with the power-law radial cloud distribution using LBT imaging astrometry as well as GRAVITY+ data of lensed images B and C. The uncertainties represent the 68.3\% confidence intervals.}
  \label{extdatatab:ptj1330_blrlens}
  \begin{tabular}{llll}
    \hline
    Parameter & Value & Prior & Meaning \\
    \hline
    \multicolumn{4}{c}{\textit{\bf BLR model}} \\ \hline
    $r_{\rm in}$ & $8.4^{+2.3}_{-1.8}$ & $\log\mathcal{U}(2, 150)$ & inner radius of the cloud distribution (light-days) \\
    $r_{\rm out}$ & $411^{+133}_{-99}$ & $\log\mathcal{U}(30, 1000)$ & outer radius of the cloud distribution (light-days) \\
    $a$ & $-1.402^{+0.076}_{-0.079}$ & $\mathcal{U}(-2.5, 1.5)$ & radial power-law index, $dN/dr\propto r^{a}$ \\
    $h$ & $0.286^{+0.044}_{-0.049}$ & $\mathcal{U}(0.05, 0.7)$ & vertical thickness, $z/r\sim\mathcal{N}(0,h)$ \\
    $\log M_{\rm BH}$ & $8.56^{+0.17}_{-0.16}$ & $\mathcal{U}(7, 10)$ & black-hole mass ($M_\odot$) \\
    $i$ & $8.8^{+2.0}_{-2.1}$ & $\mathcal{U}(2, 75)$ & inclination of the disc axis (deg; 0 = face-on) \\
    PA & $335.2^{+4.8}_{-8.5}$ & $\mathcal{U}(0, 360)$ & position angle of the receding side, E of N, source plane (deg) \\
    $\tau_0$ & $3.4^{+1.1}_{-1.2}$ & $\mathcal{U}(0, 5)$ & obscuration optical depth of the far-side screen \\
    $f_{\rm peak}$ & $3.031^{+0.098}_{-0.095}$ & $\log\mathcal{U}(0.5, 10)$ & line peak over continuum, unlensed source \\
    $v_{\rm sys}$ & $49\pm18$ & $\mathcal{U}(-800, 800)$ & systemic velocity shift w.r.t. line peak (km\,s$^{-1}$) \\ \hline
    \multicolumn{4}{c}{\textit{\bf Macro-lens model}} \\ \hline
    $\theta_{\rm E}$ & $0.4519^{+0.0048}_{-0.0045}$ & $\mathcal{N}(0.454, 0.0114)$ & Einstein radius of the SIE (arcsec) \\
    $q$ & $0.616^{+0.054}_{-0.062}$ & $\mathcal{N}(0.541, 0.204)$ & axis ratio of the SIE \\
    $\phi_q$ & $87.0^{+1.9}_{-2.3}$ & $\mathcal{N}(88.2, 5.9)$ & major-axis angle, counter-clockwise from East (deg) \\
    $x_{\rm L}$ & $-0.0013^{+0.0025}_{-0.0026}$ & $\mathcal{N}(-0.00133, 0.00829)$ & lens centre, East of the reference (arcsec) \\
    $y_{\rm L}$ & $-0.020^{+0.019}_{-0.016}$ & $\mathcal{N}(-0.00515, 0.0414)$ & lens centre, North of the reference (arcsec) \\
    $\gamma_{\rm ext}$ & $0.066^{+0.017}_{-0.016}$ & $\mathcal{N}(0.0908, 0.0855)$ & external shear \\
    $\phi_\gamma$ & $71.2^{+6.4}_{-7.3}$ & $\mathcal{N}(76.9, 22.1)$ & external shear angle, counter-clockwise from East (deg) \\
    \hline
    \multicolumn{4}{c}{\textit{\bf Per-image factors}} \\ \hline
    $\mu_{{\rm c},B}$ & $1$ & fixed & continuum factor of image B relative to the lens model \\
    $\mu_{{\rm c},C}$ & $0.591^{+0.027}_{-0.022}$ & $\log\mathcal{U}(0.2, 5)$ & continuum factor of image C relative to the lens model \\
    $\mu_{{\rm l},C}$ & $0.745^{+0.036}_{-0.032}$ & $\log\mathcal{U}(0.2, 5)$ & line-flux factor of image C relative to the lens model \\
    $\Delta x_{{\rm c},B}$ & $-7.9\pm1.6$ & $\mathcal{U}(-30, 30)$ & continuum offset of image B, East ($\mu$as) \\
    $\Delta y_{{\rm c},B}$ & $1.4\pm1.7$ & $\mathcal{U}(-30, 30)$ & continuum offset of image B, North ($\mu$as) \\
    $\Delta x_{{\rm c},C}$ & $-2.8^{+2.2}_{-2.4}$ & $\mathcal{U}(-30, 30)$ & continuum offset of image C, East ($\mu$as) \\
    $\Delta y_{{\rm c},C}$ & $5.1^{+1.9}_{-2.0}$ & $\mathcal{U}(-30, 30)$ & continuum offset of image C, North ($\mu$as) \\
    \hline
  \end{tabular}
\end{sidewaystable*}

\newpage

\begin{figure}
    \centering
    \includegraphics[width=1.0\linewidth]{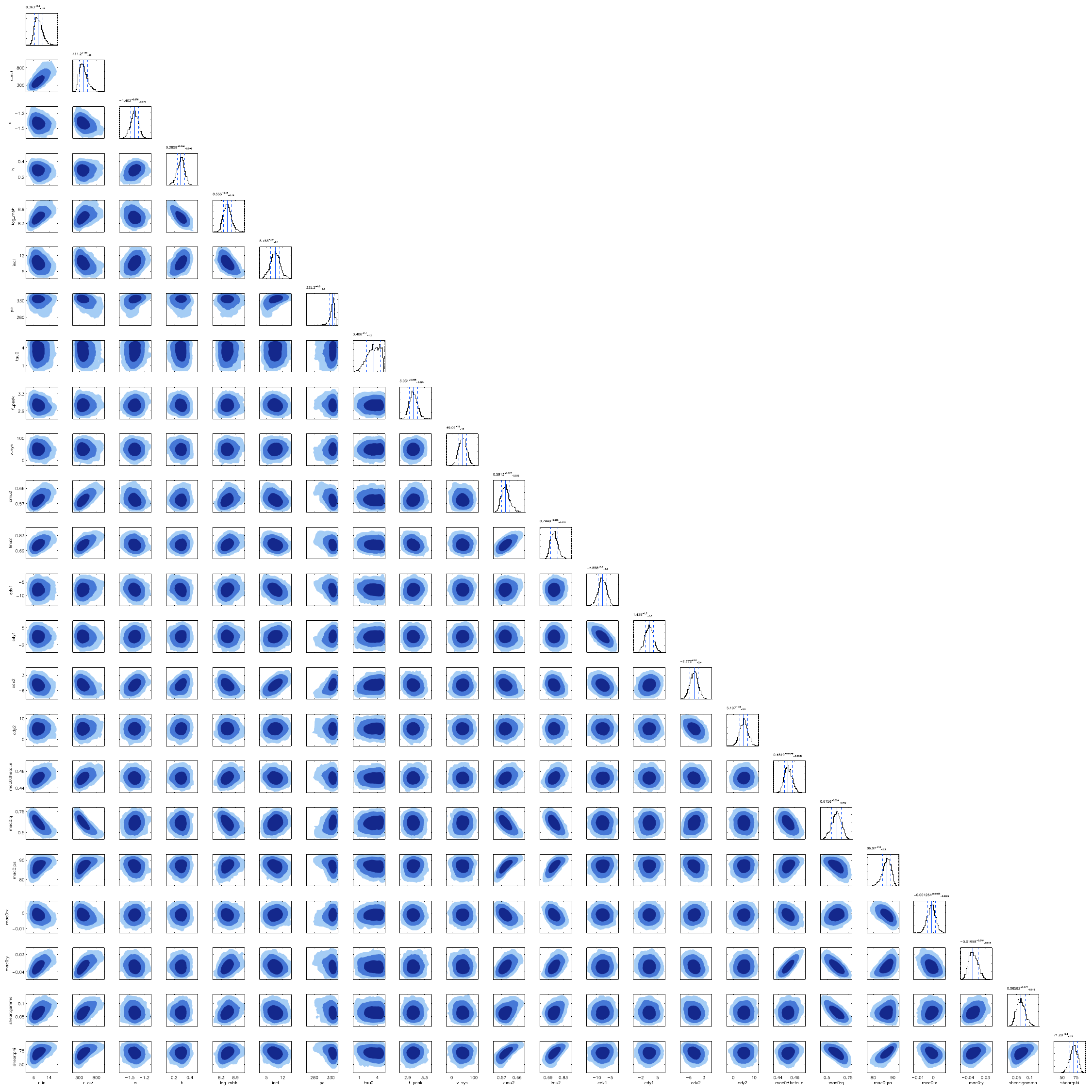}
    \caption{Posterior corner plot for joint BLR+lens model with the power-law radial cloud distribution. The contours indicate 68.3\%, 95.4\%, and 99.7\% levels (dark blue to light blue). The solid line in the 1D marginalised posterior plot indicates the median parameter value and the dashed lines show the 68.3\% confidence interval.}
    \label{extdatafig:corner_s2}
\end{figure}

\newpage

\begin{figure}
    \centering
    \includegraphics[width=1.0\linewidth]{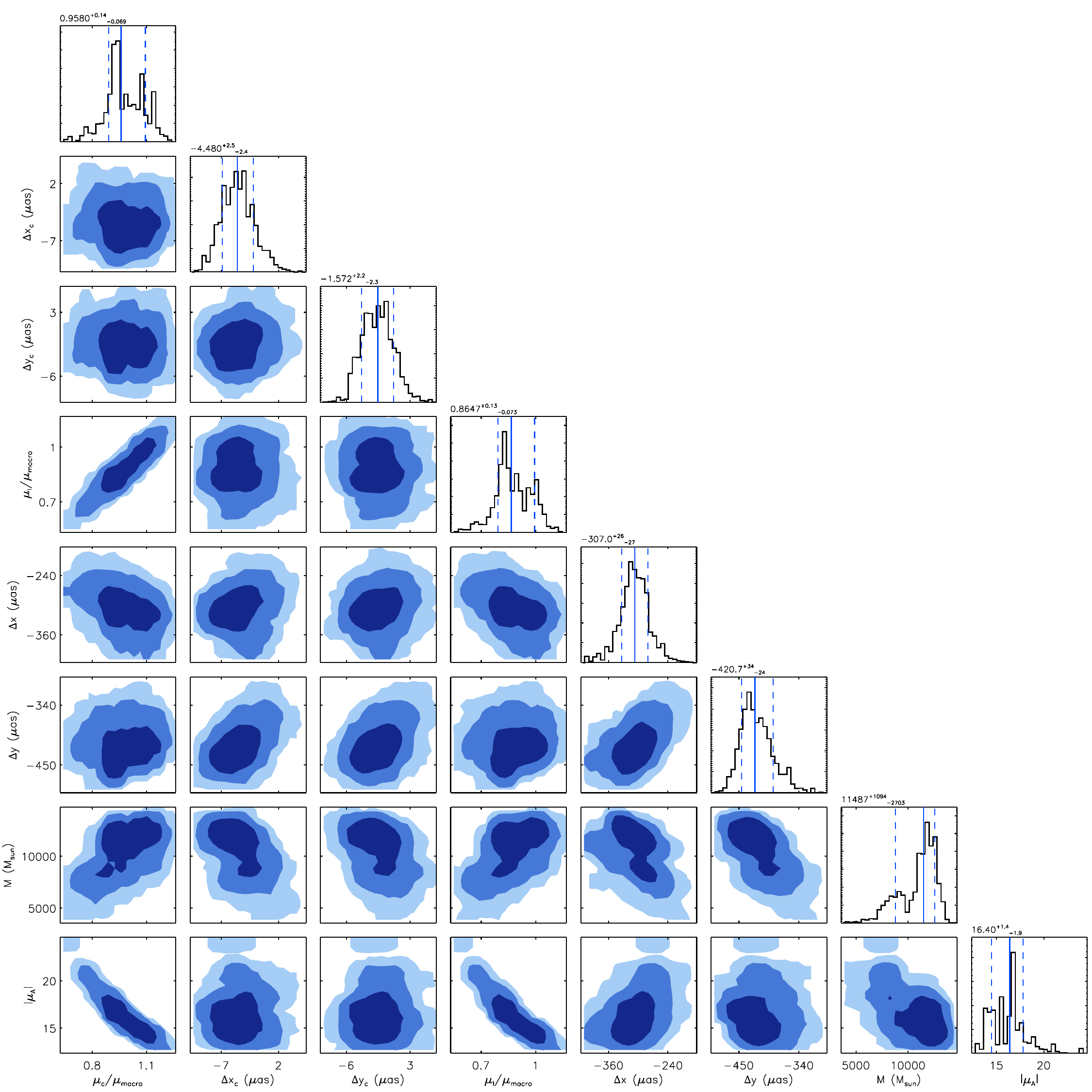}
    \caption{Posterior corner plot for parameters of the perturber point mass model. The contours indicate 68.3\%, 95.4\%, and 99.7\% levels (dark blue to light blue). The solid line in the 1D marginalised posterior plot indicates the median parameter value and the dashed lines show the 68.3\% confidence interval.}
    \label{extdatafig:corner_point}
\end{figure}

\newpage 

\begin{figure}
    \centering
    \includegraphics[width=0.97\linewidth]{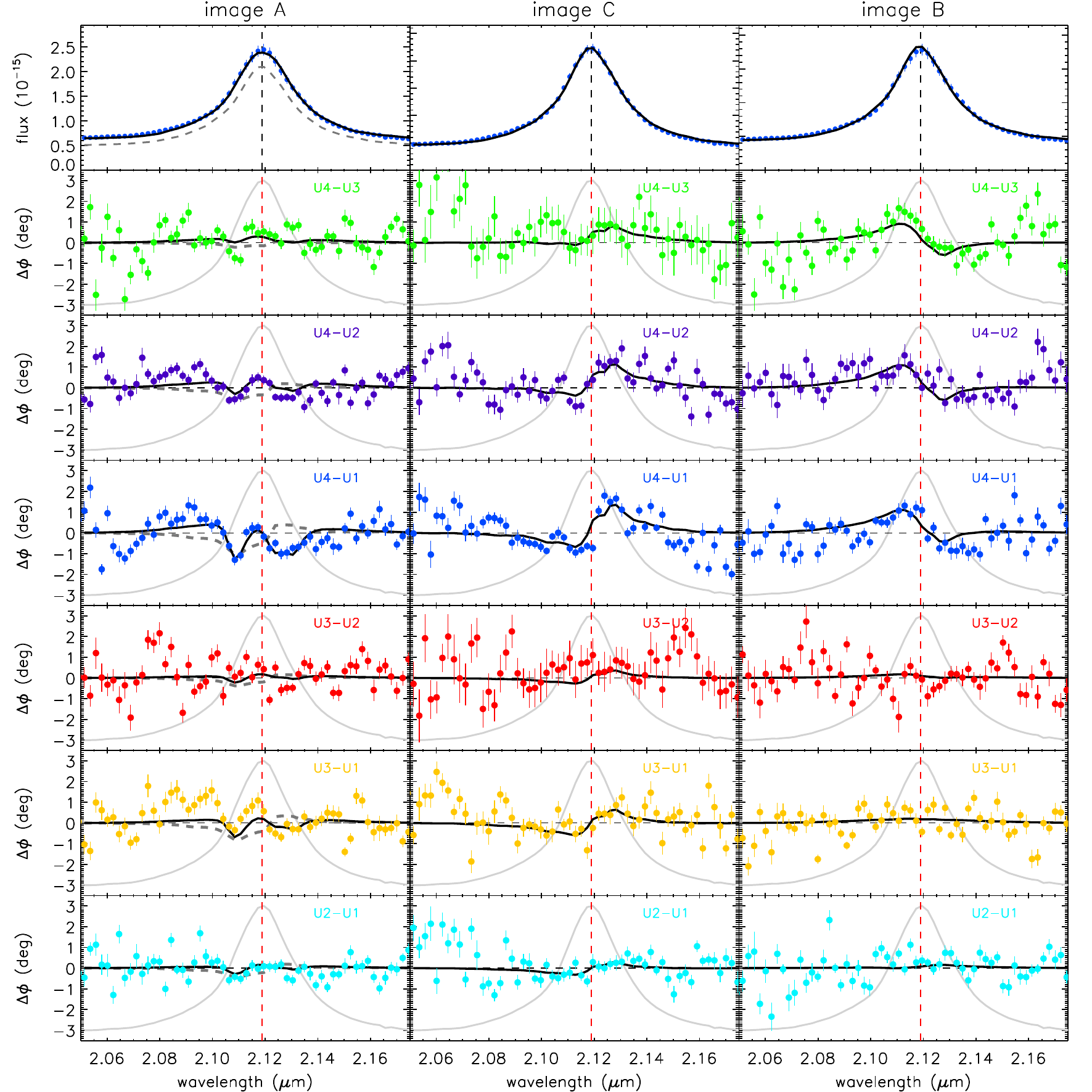}
    \caption{Fluxes (top panel) and differential phases $\Delta\phi$ (lower panels) for all six baselines for images A, C, and B. The black solid lines highlight the best fit of the BLR+lens model with the additional point-mass perturber near image A. The grey-dashed line in image A shows the BLR+lens model only, illustrating the poor fit to image A without a perturber. The fits are based on the astrometry of images A, B, C, and D from LBT imaging \citep{davies26}, fluxes, differential phases and differential visibilities of images B and C from GRAVITY+, with the closure phases taken as upper limits. The bar at the bottom of each panel shows the velocity range used for model fitting.}
    \label{extdatafig:dphi_perturber}
\end{figure}

\newpage

\begin{figure}
    \centering
    \includegraphics[width=1.0\linewidth]{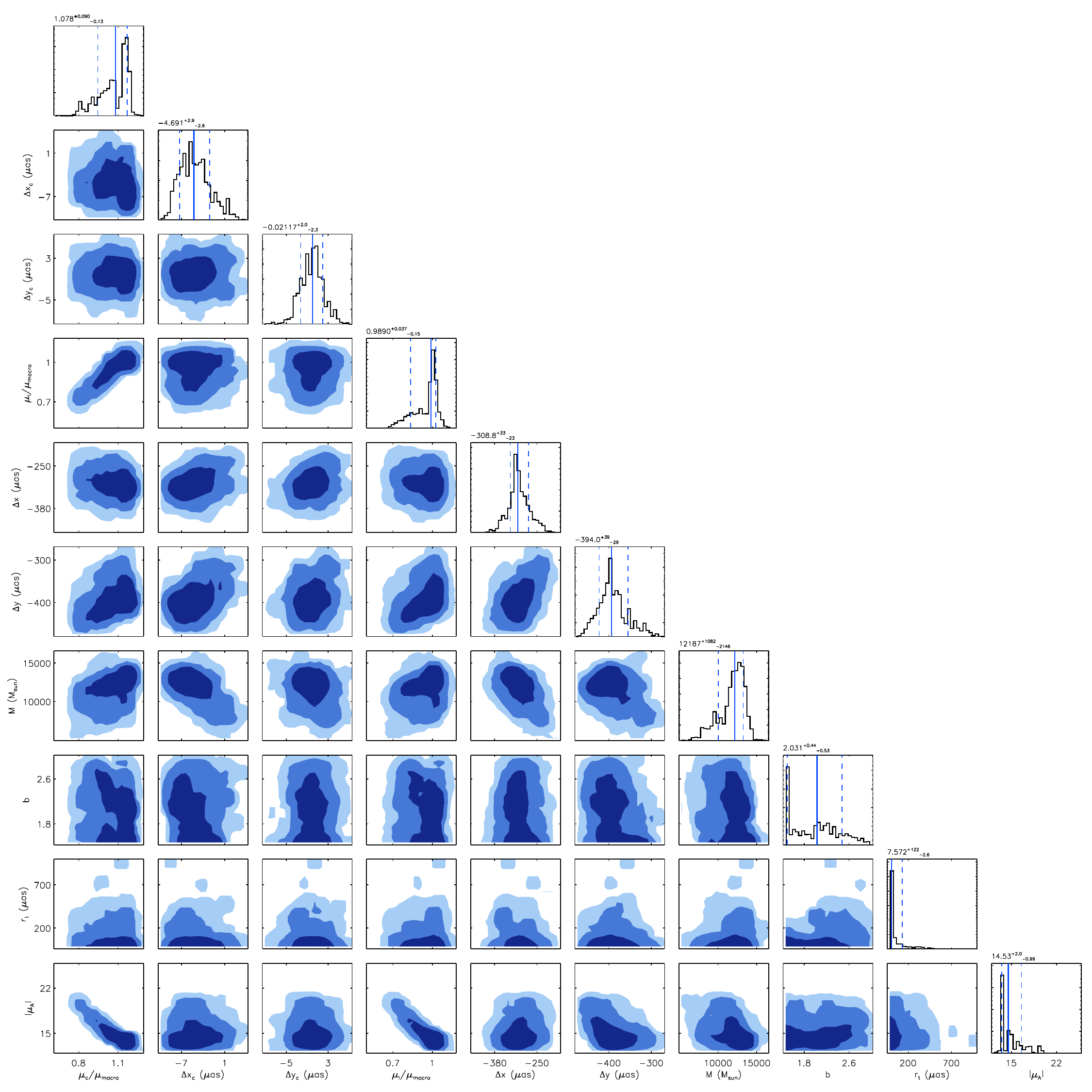}
    \caption{Posterior corner plot for parameters of the perturber power-law model. The contours indicate 68.3\%, 95.4\%, and 99.7\% levels (dark blue to light blue). The solid line in the 1D marginalised posterior plot indicates the median parameter value and the dashed lines show the 68.3\% confidence interval.}
    \label{extdatafig:corner_powerlaw}
\end{figure}

\newpage

\begin{figure}
    \centering
    \includegraphics[width=1.0\linewidth]{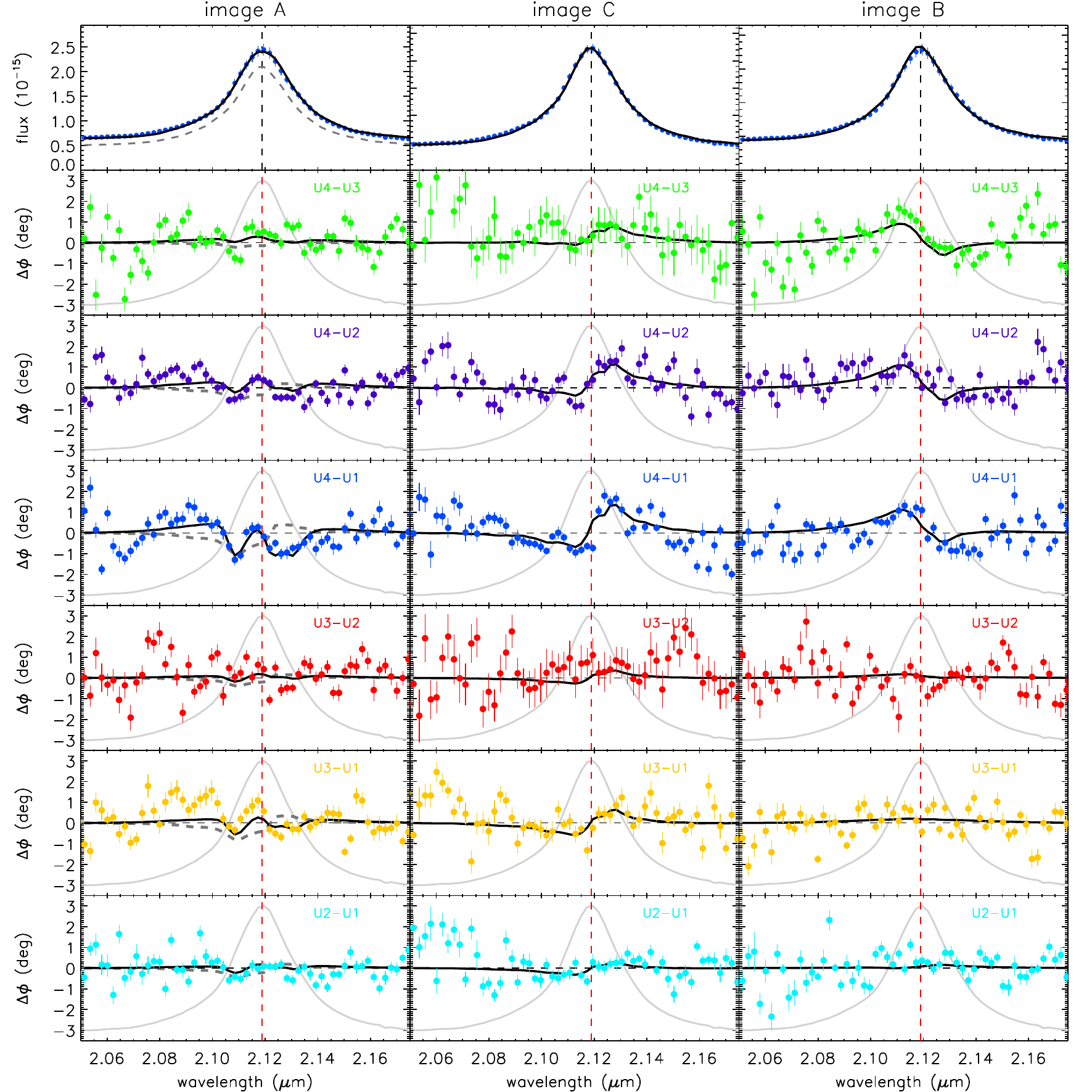}
    \caption{Fluxes (top panel) and differential phases $\Delta\phi$ (lower panels) for all six baselines for images A, C, and B. The black solid lines highlight the best fit of the BLR+lens model with the additional perturber with a truncated power-law mass distribution near image A. The grey-dashed line in image A shows the BLR+lens model only, illustrating the poor fit to image A without a perturber. The fits are based on the astrometry of images A, B, C, and D from LBT imaging \citep{davies26}, fluxes, differential phases and differential visibilities of images B and C from GRAVITY+, with the closure phases taken as upper limits. The bar at the bottom of each panel shows the velocity range used for model fitting.}
    \label{extdatafig:dphi_perturber_pl}
\end{figure}

\newpage

\begin{figure}
    \centering
    \includegraphics[width=1.0\linewidth]{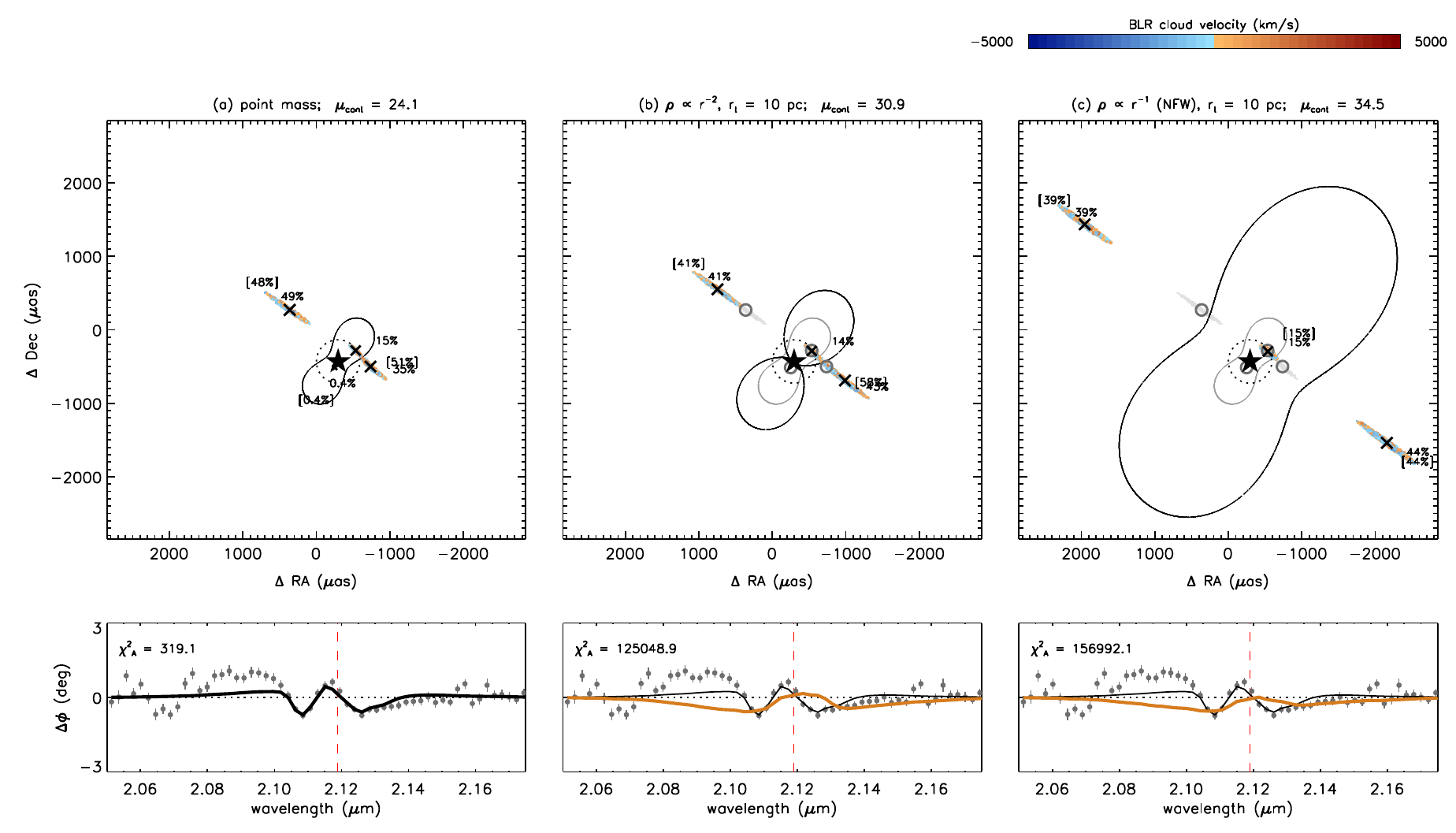}
    \caption{Illustration of the effect of different enclosed mass on the subimage positions, flux ratios and magnifications and how it affects the amplitude of the \textit{W}-feature. Panel (a) shows the point mass, panel (b) represents a $\rho \propto r^{-2}$ profile, and panel (c) is for an NFW profile with $\rho \propto r^{-1}$ and a concentration of $c=15$. The star indicates the position of the perturber and the black lines indicate the critical lines of the model, with the point mass critical line shown in grey in all panels as a reference. The (b) and (c) profiles have been truncated at $r_t=10\,\mathrm{pc}$, which is about half the tidal radius. The enclosed mass for all three models has been kept constant within the position of the first bright image (dotted circle). The black crosses show continuum source images -- 4 for the point mass, 3 for the profiles. The black numbers and numbers in brackets represent the rounded relative flux contributions of the continuum and BLR models, respectively. The grey circles and shaded areas in the (b) and (c) panels highlight the position of the continuum and BLR in the point mass as a reference for how the images shift: additional mass between the image positions will move them further away and make the arrangement more symmetrical, leading to a decrease in the differential phase signal. At the same time, the total magnification will increase, with the continuum magnification $\mu_{\rm cont}$ given in the panel heading. The lower panels show the respective differential phase signal and $\chi^2$ values within the $\pm4,000\,\mathrm{km/s}$ fitting range. The black line in all panels represents the point mass fit as the reference. The H$\alpha$ line centre is indicated by the red-dashed line.}
    \label{extdatafig:A_profiles}
\end{figure}


\end{appendices}


\end{document}